\documentclass[12pt]{iopart}
\usepackage{xcolor}
\usepackage{amssymb}
\usepackage{array}
\usepackage{graphicx}
\usepackage{hyperref}
\expandafter\let\csname equation*\endcsname\relax
\expandafter\let\csname endequation*\endcsname\relax
\usepackage{amsmath}

\newcommand{\mean}[1]{\left\langle #1 \right\rangle}

\begin{document}

\title[Time-dependent noisy voter dynamics]{Transient phases and memory effects in the noisy voter model with time-dependent rates}

\author{Miguel Aguilar-Janita\(^{1,2}\), Nagi Khalil\(^3\)}
\address{\(^1\)Departamento de F\'{\i}sica,
  Universidad de Extremadura, 06006 Badajoz,
  Spain}
   \address{\(^2\)Dipartimento di Fisica, Sapienza Universit\`a di Roma,  00185 Rome, Italy}
\address{\(^3\)Departamento de Física y Matemáticas \&  Grupo Interdisciplinar de Sistemas Complejos (GISC), Universidad de Alcalá, 28805 Alcalá de Henares, Spain}
\ead{miguel.aguilarjanita@uniroma1.it, nagi.khalil@uah.es}

\vspace{10pt}
\begin{indented}
\item[] \today 
\end{indented}

\begin{abstract}
  We study the noisy voter model with a time-dependent imitation probability $q(t)$, which controls the competition between social copying and spontaneous opinion changes. We show that when $q(t)$ varies in time, even in the fully connected case, the system exhibits a rich set of transient probability-distribution shapes. In quenches across $q_c$, the distribution necessarily passes through characteristic multimodal morphologies, which we classify by the number and structure of their extrema. Under periodic driving, the dynamics converges to a periodic state whose sequence of transient shapes depends on the driving parameters. We also investigate memory effects using a three-step Kovacs protocol. On a complete graph, matching the variance to its stationary value prevents any subsequent evolution of this observable, whereas matching the fourth central moment produces a pronounced Kovacs hump. Monte Carlo simulations on Erd\H{o}s--R\'enyi and scale-free networks reveal a similar fourth-moment response, together with a weaker memory effect in the variance. This reveals hidden memory in an otherwise simple Markovian model. Our results provide a unified description of dynamical phenomena in time-dependent noisy voter dynamics.
\end{abstract}

%

\submitto{\JSTAT}

\maketitle
%
%

\section{Introduction}

Binary-state interacting particle systems are among the simplest and most widely used models in nonequilibrium statistical physics. Within this family, the voter model \cite{clifford1973model,holley1975ergodic} occupies a central position as a paradigmatic example of purely imitative dynamics, with applications ranging from opinion formation and cultural dissemination to biological competition and population genetics~\cite{castellano2009statistical,liggett_85,stbaetal26}. In its standard formulation, agents copy the state of randomly chosen neighbours, a mechanism that tends to promote local consensus and eventually drive the system to full ordering. Although analytically tractable, this purely imitative rule is often too restrictive for empirical situations, where spontaneous opinion changes, individual fluctuations, or random switching events are known to play an essential role.

The noisy voter model (NVM) incorporates these spontaneous changes through a spontaneous-flipping probability that competes with social imitation~\cite{kirman1993ants,granovsky_spa95,fernandez-garcia:14}. In the convention used here, $q$ denotes the imitation probability, so spontaneous flips occur with probability $1-q$. For constant $q$, the stationary behaviour on a complete graph is fully understood: the stationary distribution of the fraction $\nu$ of nodes in state $1$ is unimodal when spontaneous flipping dominates (small $q$), bimodal when imitation dominates (large $q$), and becomes flat at the critical value $q_c = N/(N+1)$  with \(N\) the number of particles. These three regimes, which interpolate between disorder and quasi-consensus, have motivated the use of the NVM as a minimal model of opinion dynamics~\cite{fernandez-garcia:14, peralta2022opinion,carro2016noisy,khalil2018zealots}, financial herding~\cite{lux1999scaling,alfarano2005estimation, alfarano2008time,milakovic2009network, carro2015markets}, and switching phenomena in biological and ecological systems~\cite{loscar2021noisy,baglietto2018flocking,martinez2021species}.

In recent years there has been growing interest in extending voter and noisy voter dynamics to incorporate some form of temporal heterogeneity or memory. One line of work introduces \emph{aging}: the probability that an agent updates depends on the time spent in its current state. In the pure voter model with aging, this leads to a rich ordering dynamics, including frozen configurations or slow, power-law ordering depending on the age-dependent activation kernel~\cite{peralta2020ordering,peralta2020reduction}. Related extensions of the noisy voter model include nonlinear interactions and aging mechanisms, which render the herding--to--non-herding transition robust in the thermodynamic limit and generate novel phase behaviour~\cite{artime2019herding}. 

Another strand of research has focused more directly on time-dependent or fluctuating environments in noisy voter-type models. In financial applications, Carro \emph{et al.}~\cite{carro2015markets} considered a herding model in which traders are influenced by an external, time-varying information signal, which acts as a dynamic bias favouring one of the two states; they characterised the conditions under which the market output amplifies, precisely tracks, or undervalues the incoming information. Periodic driving has also been studied in a contrarian voter model, where an oscillating external field favours one opinion or the other~\cite{gimenez2022contrarian}. More recently, Caligiuri and Galla~\cite{caligiuri2023noisy} studied noisy voter models in randomly switching environments, where the herding-to-noise ratio jumps stochastically between a finite set of values. They showed that such switching can produce heterogeneous and polarised multi-peak stationary distributions. From a different angle, Kazakevi\v{c}ius and Kononovicius~\cite{kazakevicius23} introduced the scaled voter model, a generalization of the noisy voter model with a herding strength that grows as a power-law function of time. In the large-$N$ limit, the resulting dynamics can be described in terms of scaled Brownian motion, displaying anomalous diffusion and apparent long-range memory despite the underlying Markovian rules.

These works demonstrate that temporal heterogeneity---either in the form of aging, explicitly time-dependent flip rates, or randomly switching environments---can dramatically affect the ordering properties, stationary states, and effective memory of voter-type models. However, several basic questions about the time-dependent behaviour of the noisy voter model with generic deterministic rates remain open. In particular:
\begin{itemize}
    \item What kinds of transient shapes can the probability distribution $P(\nu,t)$ acquire when the imitation probability $q(t)$ varies smoothly or discontinuously in time?
    \item How do quenches across the critical point $q_c$ affect the evolution of the distribution?
    \item Under periodic modulation of $q(t)$, does the system generically reach a periodic state, and what is the qualitative structure of this state in terms of the sequence of distribution shapes within each period?
    \item Can such a simple Markovian two-state model display memory effects, and if so, which observables reveal them?
\end{itemize}

We address these questions by studying the noisy voter model on a complete graph with an arbitrary time-dependent imitation probability $q(t)$. We derive the exact master equation for the distribution $P(\nu,t)$ and closed evolution equations for its first two moments. The moment equations constrain the possible dynamics for any choice of $q(t)$. We examine features of the distribution beyond the first two moments by solving the master equation numerically and comparing the results with Monte Carlo simulations.

Our results reveal several dynamical phenomena that are absent in the stationary case. First, we show that when $q(t)$ crosses the critical value $q_c$, the distribution necessarily develops characteristic transient multimodal morphologies which we classify by the number and structure of their extrema. These transient shapes appear robustly under generic quenches and constitute a systematic sequence whenever the system is driven across $q_c$. Second, under periodic driving of the imitation probability, the system always converges to a periodic state, but the \emph{sequence of transient shapes within each period} can be remarkably complex. The structure of this periodic response depends sensitively on the amplitude and frequency of the modulation, even when the system remains within the same stationary phase for all instantaneous values of $q(t)$.

Finally, we investigate memory phenomena through a three-step Kovacs protocol. Owing to the existence of an exact closed evolution equation on the complete graph, the variance $\mu_2(t)$ can be tuned to display no Kovacs hump. In sharp contrast, the fourth moment $\mu_4(t)$ exhibits a clear and robust memory effect. This demonstrates that the time-dependent noisy voter model constitutes a minimal Markovian system in which hidden memory is encoded in higher-order cumulants even when lower moments behave in a memoryless manner.

We also perform Monte Carlo simulations on Erd\H{o}s--R\'enyi and scale-free networks. In both network classes, we recover the main qualitative features observed on the complete graph: transient changes in the shape of $P(\nu,t)$ following quenches, a periodic response under periodic driving, and Kovacs memory in the fourth moment.
 
The remainder of the paper is organised as follows. In Section ~\ref{sec:model} we define the model and derive the exact evolution equations for the first moments. Section~\ref{sec:quenching} analyses quenches and the resulting transient shape transitions. Section~\ref{sec:periodic} studies periodic driving and the structure of the asymptotic periodic state. Section~\ref{sec:memory} presents the Kovacs protocol and the associated memory effects. The appendices contain technical derivations and additional details.

\section{The model}\label{sec:model}

We consider \(N\)  particles, each one represented by a node of a connected and undirected network \(\Sigma=\{1,\dots,N\}\). The connectivity of the particles is given by the adjacency matrix \(A\): two nodes \(\sigma,\,\tau\in \Sigma\) are connected if \(A_{\sigma \tau}=1\) and \(A_{\sigma \tau}=0\) otherwise. Here, we also consider that all agents are self-connected: \(A_{\sigma \sigma}=1\) for all \(\sigma\in\Sigma\). 

A node/particle \(\sigma\in\Sigma\) can be in two possible states \(s_\sigma\in\{0,1\}\). Hence, at a given time, the state of the system \(S\) is completely defined by the state of each particle, \(S=\{s_\sigma,\, \sigma\in\Sigma\}\). Moreover, we assume \(S\) evolves according to the following rules:
\begin{itemize}
\item[(a)] The system is initialized at some state \(S\), with a given probability \(P(S,0)\).  
\item[(b)] At a time \(t\):
  \begin{itemize}
  \item[(b1)] A node \(\sigma\) and then one of its neighbours \(\nu\) are chosen at random.
  \item[(b2)] Node \(\sigma\) copies the state of node \(\nu\) (\(s_\sigma\to s_\nu\)) with probability \(q(t)\) or changes her state (\(s_\sigma\to 1-s_\sigma\)) with probability \(1-q(t)\), with \(q(t)\in[0,1]\) being a function of time. 
  \end{itemize}
\item[(c)] Each single-node update attempt advances time by \(\Delta t\), so \(t/\Delta t\) counts attempts.
\end{itemize}

The previous dynamics translates into a master equation for the probability \(P(S,t)\ge 0\) of finding the system in state \(S\) at time \(t\):
\begin{equation}
  \label{eq:masterpst}
  \partial_t P(S,t)=\sum_{\sigma\in\Sigma}\left\{(E_\sigma^+-1)[\Pi^-_\sigma(S,t) P(S,t)]+(E_\sigma^--1)[\Pi^+_\sigma(S,t) P(S,t)]\right\},
\end{equation}
where \(\partial_t\) is the discrete time derivative
\begin{equation}
  \partial_t P(S,t)=\frac{P(S,t+\Delta t)-P(S,t)}{\Delta t},
\end{equation}
and \(E_\sigma^+\) (\(E_\sigma^-\)) is an operator acting on the argument \(S\) of any state function by increasing (decreasing) the state of node \(\sigma\) by one: \(s_\sigma\to s_\sigma+1\) (\(s_\sigma\to s_\sigma-1\)). In addition, the functions \(\Pi_\sigma^\pm(S,t)\) are transitions rates, or probabilities per unit of time \(\Delta t\), given by 
\begin{eqnarray}
  && \Pi_\sigma^+(S,t)=\frac{1-s_\sigma}{N\Delta t}\left[1-q(t)+\frac{q(t)}{k_\sigma}\sum_{\tau}A_{\sigma \tau}s_\tau\right], \\
  && \Pi_\sigma^-(S,t)=\frac{s_\sigma}{N\Delta t}\left[1-q(t)+\frac{q(t)}{k_\sigma}\sum_{\tau}A_{\sigma \tau}(1-s_\tau)\right].
\end{eqnarray}
The factor \(1/N\) is the probability of choosing node \(\sigma\). Here \(k_\sigma\) is the degree (number of connections) of node \(\sigma\). Explicit expressions for \(q(t)\) will be considered later.

Equation \eqref{eq:masterpst} is associated to a discrete-time markovian dynamics where nodes changes asynchronously. It must be solved with the initial value \(P(S,0)\) and the normalization condition
\begin{equation}
  \sum_{S}P(S,t)=1.
\end{equation}

The structure of the rates suggests writing them as a function of the fraction \(\nu_\sigma\) of nodes in the neighbourhood of \(\sigma\) with state \(1\):
\begin{equation}
  \nu_\sigma=\frac{1}{k_\sigma}\sum_{\tau}A_{\sigma \tau}s_\tau.
\end{equation}
This way, the rates become
\begin{eqnarray}
  && \Pi_\sigma^+(S,t)=\frac{1-s_\sigma}{N\Delta t}\left[1-q(t)(1-\nu_\sigma)\right], \\
  && \Pi_\sigma^-(S,t)=\frac{s_\sigma}{N\Delta t}\left[1-q(t)\nu_\sigma\right].
\end{eqnarray}

\subsection{Mean field}

In the simplest structural situation we have a fully-connected network. On the complete graph, the transition probabilities for the global fraction \(\nu\) of nodes in state \(1\) depend on the configuration only through \(\nu\). Moreover, it is readily seen that the probability \(P(\nu,t)\) of finding the system with a fraction \(\nu\) at time \(t\) obeys the following master equation
\begin{equation}
  \label{eq:master2}
  \partial_tP(\nu,t)=(E^+-1)[\pi^-(\nu,t)P(\nu,t)]+(E^--1)[\pi^+(\nu,t)P(\nu,t)],
\end{equation}
where \(E^\pm\) change the argument \(\nu\) of any function \(f(\nu)\) as \(E^\pm f(\nu)=f(\nu\pm \frac{1}{N})\) and the new rates are
\begin{eqnarray}
  \label{eq:pimas}
  && \pi^+(\nu,t)=\frac{1-\nu}{\Delta t}[1-q(t)(1-\nu)], \\
  \label{eq:pimen}
  && \pi^-(\nu,t)=\frac{\nu}{\Delta t}[1-q(t)\nu].
\end{eqnarray}

As in the general case, the master equation has to be solved with an initial value \(P(\nu,0)\) and the normalization condition
\begin{equation}
  \sum_\nu P(\nu,t)=1,
\end{equation}
where the sum extends to the values \(\nu\in\{0,1/N,2/N,\dots, 1\}\).

We notice the important symmetry property
\begin{equation}
  \label{eq:pisymm}
  \pi^+(1-\nu,t)=\pi^-(\nu,t),
\end{equation}
for any \(\nu\) and \(t\). This gives rise to a family of symmetric solutions to the master equation:
\begin{equation}
  \label{eq:symm}
  P(\nu,t)=P(1-\nu,t), 
\end{equation}
for \(\nu\in\{0,1/N,\dots, 1\}\) and \(t\ge t_0\) for some time \(t_0\). See the proof in \ref{app:symmetry}. Moreover, it can be seen by analysing the moments of \(P\) that the probability function always tends to be symmetric as time rises, regardless the functional form of \(q(t)\), see the analysis in \ref{app:moments}.

\section{Quenching dynamics}\label{sec:quenching}

A quench is an instantaneous change of the control parameter. In the present
model, we prepare the system in the stationary distribution
\(P_{\mathrm{st}}(\nu\mid q_0)\), with \(0\le\nu\le1\), and at \(t=0\) abruptly change the
imitation probability from \(q_0\) to a new constant value
\(q_{\mathrm{st}}\). The subsequent evolution is therefore the relaxation of an
initial stationary state towards the stationary distribution selected by the
post-quench rate, \(P_{\mathrm{st}}(\nu\mid q_{\mathrm{st}})\). This protocol isolates how
the shape of the probability mass function changes when the system is forced within
one phase or across the unimodal--bimodal transition. We first analyse the
mean-field case and then test the same scenario on complex networks.

\subsection{Mean field}

At the mean-field level with \(q\ne 0,1\), all moments of the probability function become constant as time rises and the probability function reaches its steady-state form \(P_{\mathrm{st}}(\nu\mid q)\), given by Eq.~\eqref{eq:pstac} in \ref{app:constantrate-shapes}. Hence, the evolution of the system is given by the difference between \(P(\nu,0)\) and \(P_{\mathrm{st}}(\nu\mid q)\). 

The model has three stationary phases~\cite{kirman1993ants,alfarano2008time}, distinguished by the shape of the stationary distribution \(P_{\mathrm{st}}\) :
\begin{itemize}
\item[-] Unimodal phase: \(P_{\mathrm{st}}\) has one central maximum, at \(\nu=1/2\) for even \(N\), or two central maxima, at \(\nu=1/2\pm 1/(2N)\) for odd \(N\), and two minima at \(\nu=0,1\).
\item[-] Bimodal phase: \(P_{\mathrm{st}}\) has two extreme maxima at \(\nu=0,1\) and one (\(N\) even) or two (\(N\) odd) central minima.
\item[-] Flat phase: \(P_{\mathrm{st}}=1/(N+1)\).
\end{itemize}
The transitions from flat to any of the two other phases, and vice versa, take place only for \(q\) equal to
\begin{equation}
  q_c=\frac{N}{N+1}.
\end{equation}
For \(q<q_c\) the system reaches the unimodal phase and the bimodal phase for \(q>q_c\). 

\begin{figure}[!ht]
  \centering
  \includegraphics[width=.45\textwidth]{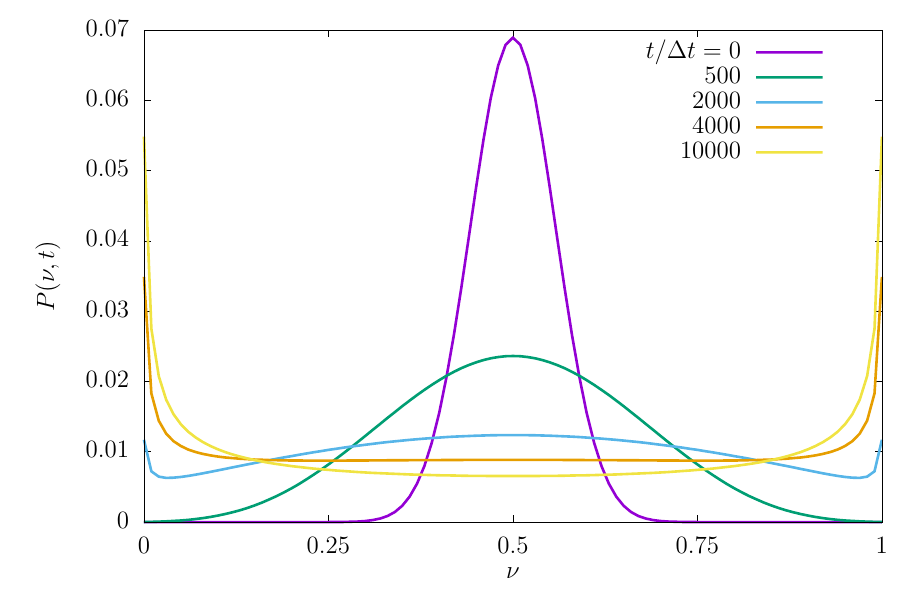}
  \includegraphics[width=.45\textwidth]{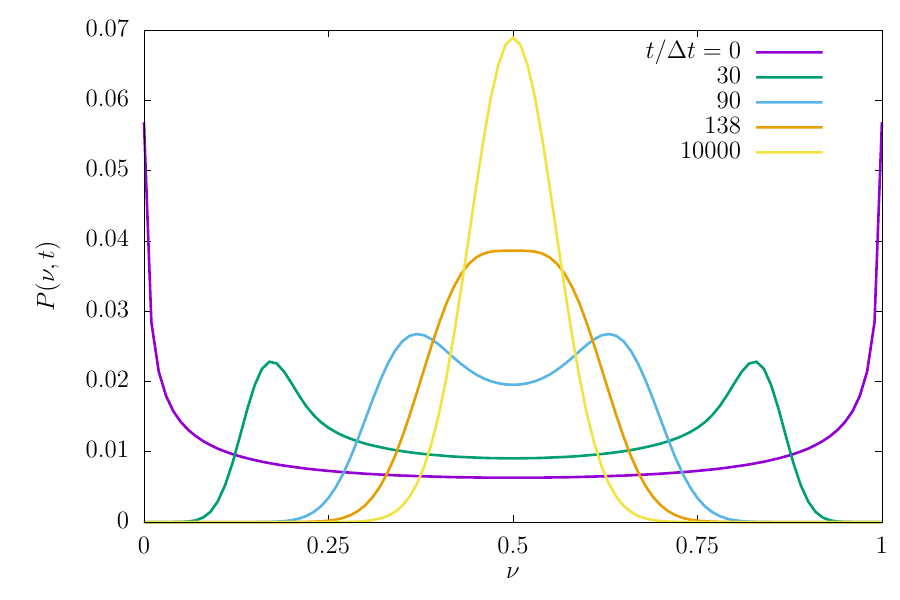}
  \caption{Time evolution of the probability function \(P(\nu,t)\) from a unimodal phase to a bimodal phase showing the W phase (left plot) and from a bimodal phase to a unimodal phase showing the M phase (right plot) of a system of \(N=100\) agents (\(q_c\simeq 0.9901\)). Left plot: \(q_0=0.4, q_{\mathrm{st}}=0.995\), and \(t/\Delta t=0,\, 500,\, 2000,\, 4000,\,10000\). Right plot: \(q_0=0.995, q_{\mathrm{st}}=0.4\), and \(t/\Delta t=0,\, 30,\, 90,\, 138,\,10000\).}
  \label{fig:1}
\end{figure}

The question to address now is how is the evolution of \(P(\nu,t)\) towards \(P_{\mathrm{st}}\). In particular, starting form any of the previous phases (unimodal, bimodal, and flat), does the system show new ones during its time evolution? It turns out that the answer depends on the values of \(q_0\) and \(q_{\mathrm{st}}\), the parameter of the initial \(P_{\mathrm{st}}(\nu\mid q_0)\) and final \(P_{\mathrm{st}}(\nu\mid q_{\mathrm{st}})\) distributions:

\begin{itemize}
\item[(a)] If \(q_0\) and \(q_{\mathrm{st}}\) are associated with the same phase, then \(P(\nu,t)\) also keeps in this phase, which is Unimodal if \(q_0,q_{\mathrm{st}}<q_c\) and Bimodal if \(q_0,q_{\mathrm{st}}>q_c\).
\item[(b)] The previous result is also true if any of the parameters is \(q_c=N/(N+1)\), regarding the flat phases as a limiting case of any of the others. 
\item[(c)] If \(q_0\) and \(q_{\mathrm{st}}\) are associated with different phases (excluding the flat one) then \(P(\nu,t)\) evolves from one phase to the other through a new one, which we call:
  \begin{itemize}
  \item[-] W phase if \(q_0<q_c\) and \(q_{\mathrm{st}}>q_c\).
  \item[-] M phase if \(q_0>q_c\) and \(q_{\mathrm{st}}<q_c\). 
  \end{itemize}
\end{itemize}
The derivation is given in~\ref{app:constantrate-shapes}. The classification holds for \(N\ge5\). The names of the new phases are given by the forms of \(P(\nu,t)\), as shown in Fig.~\ref{fig:1}. In particular, the W phase has three maxima, at $\nu=\{0,1/2,1\}$, and the M phase has three minima at $\nu=\{0,1/2,1\}$.
Related W- and M-shaped probability profiles have also appeared in other noisy-voter variants and driven binary-state models, including nonlinear noisy voter dynamics, switching environments, and polarization-induced stress~\cite{peralta2018analytical,caligiuri2023noisy,aguilar2024polarization}.

The marked asymmetry between the relaxation times of the $B \to U$ and $U \to B$ transitions, observed in Fig.~\ref{fig:1}, can be understood analytically through the evolution of the second moment $\mu_2(t)$. As shown in \ref{app:moments}, see Eq.~\eqref{eq:ecmu2}, the characteristic time scale behaves as $\tau \propto [q + 2N(1-q)]^{-1}$. Although this expression formally describes the relaxation of the variance rather than the full probability distribution $P(\nu, t)$, it captures the dominant time scale of the transition.
Physically, this asymmetry reflects a competition between deterministic driving and stochastic diffusion.
In the $B \to U$ transition ($q \ll q_c$), the dynamics are dominated by spontaneous flipping, with probability \(1-q\), which acts as a strong deterministic drift restoring the system to the disordered state $\nu=1/2$; this driving force leads to a fast relaxation scaling as $\tau \sim \mathcal{O}(N)$.
Conversely, in the $U \to B$ transition ($q \approx 1$), the drift vanishes and the potential landscape becomes effectively flat. The system must reach the ordered bimodal states primarily through stochastic diffusion (fluctuations), a much slower process characterized by a time scale $\tau \sim \mathcal{O}(N^2)$.

These findings regarding the asymmetry of time scales have significant implications for the interpretation of real-world phenomena modeled by the NVM. In the context of sociophysics and electoral processes, the timescale separation suggests that \textit{consensus is fragile, while fragmentation is robust}. The fast $\mathcal{O}(N)$ relaxation of the $B \to U$ transition implies that a highly unified or polarized electorate can disintegrate into a disordered, indecisive state rapidly if spontaneous opinion changes or external shocks become more frequent. Conversely, the slow $\mathcal{O}(N^2)$ dynamics of the $U \to B$ transition indicates that the spontaneous emergence of consensus from a fragmented population is an extremely slow process, effectively unattainable in large populations unless spontaneous flipping is suppressed for very long durations. Similarly, in financial markets, where the bimodal phase is often associated with herding behavior and high volatility, these results suggest that while trends and herding take a long time to build up through imitation, they can be dissipated relatively quickly by a sudden increase in idiosyncratic trading decisions.

\subsection{Results for some complex networks}

The analytical results discussed above have been derived for the fully connected (mean-field) version of the model, where any agent can copy the state of any other with equal probability.
In many applications, however, interactions are constrained by an underlying network and it is natural to ask whether the transient morphologies identified in the complete graph survive when the connectivity is heterogeneous.
To address this point we performed Monte Carlo (MC) simulations of the noisy voter model on two paradigmatic classes of random graphs: Erd\H{o}s--R\'enyi (ER) networks and scale-free (SF) networks.
In both cases we find the same \emph{qualitative} phenomenology as in the fully connected case: quenches across the transition produce the intermediate W and M transient phases, and the probability distribution evolves through the same sequence of multimodal ``shapes''.
The main quantitative change is that the effective critical point is no longer fixed only by \(N\), but also by the degree statistics of the network~\cite{carro2016noisy,peralta2018stochastic}.
For ensembles with \(N=100\) and mean degree close to \(4\), our numerical calibration gives \(q_c^{\rm sim}=0.991178\) for ER networks and \(q_c^{\rm sim}=0.986336\) for SF networks, to be compared with the complete-graph value \(q_c^{\mathrm{MF}}=N/(N+1)\simeq0.990099\).
These shifts are consistent with the analytical estimates reviewed in ~\ref{app:network-qc}: finite connectivity tends to raise the network crossover, whereas degree heterogeneity tends to lower it.
For each topology, we average over 70 independent network realizations in every simulated protocol and numerical calibration.

\begin{figure}[h]
    \centering
    \includegraphics[width=0.48\linewidth]{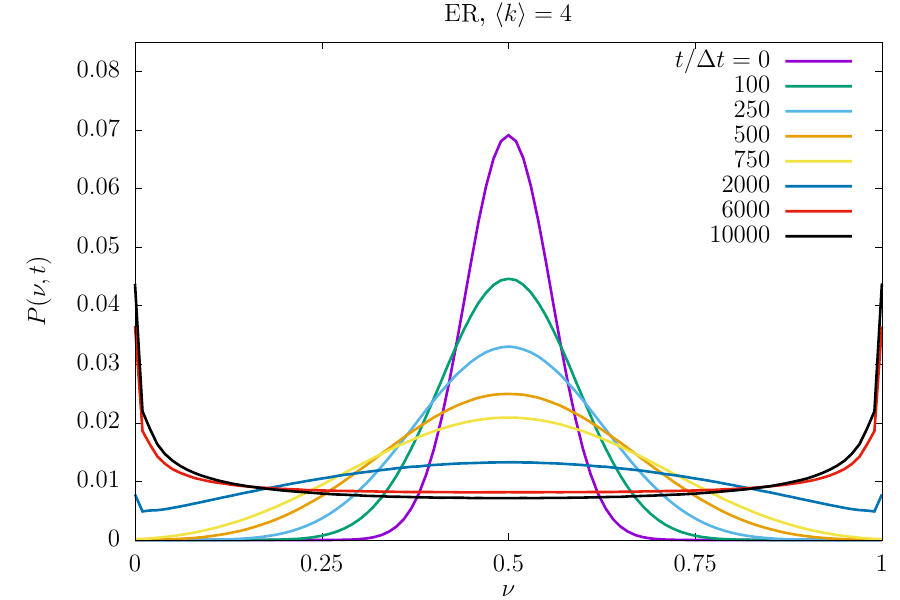}
    \includegraphics[width=.48\textwidth]{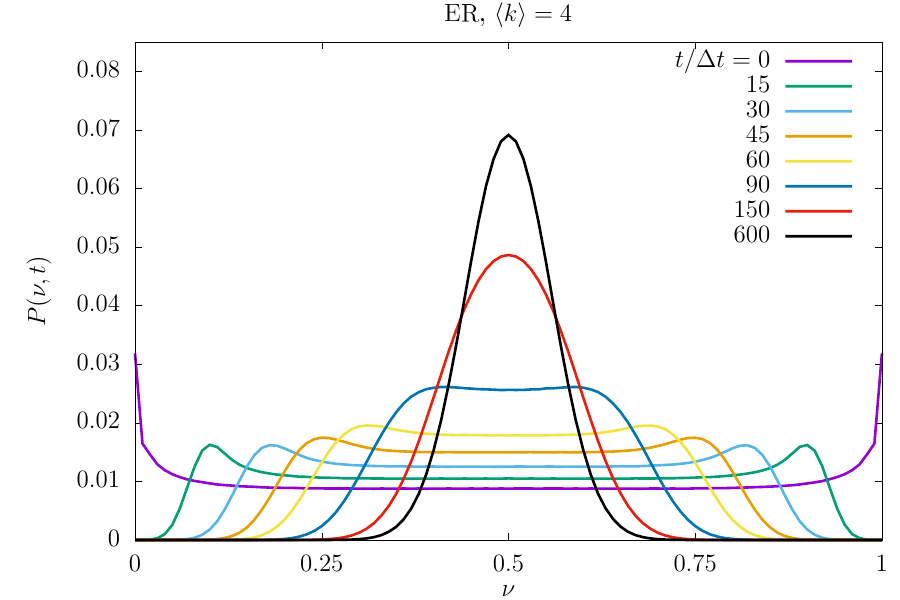}\\
    \includegraphics[width=0.48\linewidth]{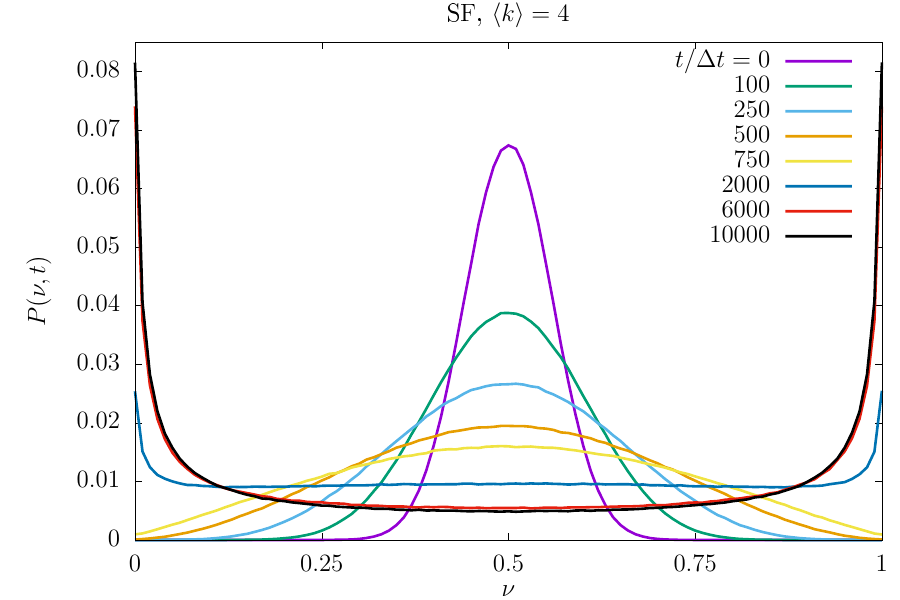}
    \includegraphics[width=.48\textwidth]{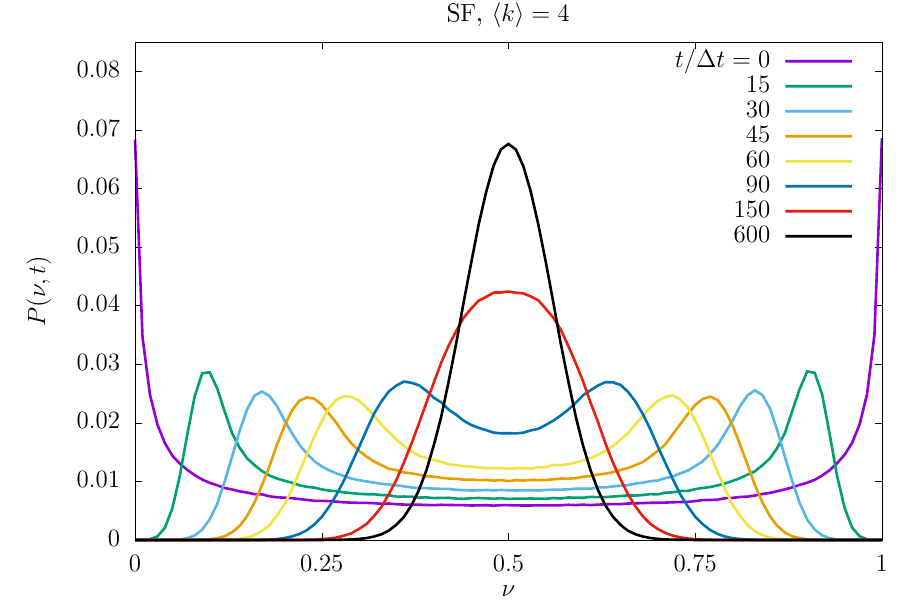}
    \caption{Time evolution of the probability function \(P(\nu,t)\) for quenches across the transition on complex networks with \(N=100\) agents and mean degree close to \(4\). The upper row corresponds to Erd\H{o}s--R\'enyi networks and the lower row to scale-free networks. In each row, the left panel shows the quench from a unimodal phase to a bimodal phase, displaying the transient W phase, and the right panel shows the quench from a bimodal phase to a unimodal phase, displaying the transient M phase. The values of \(q_0\) and \(q_{\mathrm{st}}\) are those of Fig.~\ref{fig:1}. The ER and SF curves use \(1\,010\,000\) and \(50\,000\) MC histories per network, respectively.}
    \label{fig:quench_networks}
\end{figure}

For ER networks we generate independent realizations of an undirected graph with $N$ nodes and target mean degree $\langle k\rangle=4$ in Fig.~\ref{fig:quench_networks}.
The dynamics is implemented by random sequential updates: at each elementary step we choose a node $i$ uniformly at random; with probability $q(t)$ it copies the opinion of a uniformly chosen neighbor, while with probability $1-q(t)$ it flips spontaneously.
When time is measured in Monte Carlo sweeps\footnote{ One Monte Carlo sweep consists of \(N\) attempts to flip an agent.}, \(\Delta t=1/N\).
Starting from the stationary state corresponding to $q_0$, we perform an instantaneous quench to $q_{\mathrm{st}}$ and record the time-dependent distribution $P(\nu,t)$, where $\nu$ is the fraction of nodes in state $1$.
The corresponding examples are shown in Fig.~\ref{fig:quench_networks}, which should be compared directly with Fig.~\ref{fig:1}.

We have also simulated the dynamics on SF networks generated with a power-law degree distribution $P_{\mathrm{deg}}(k)\sim k^{-\gamma}$.
Despite the strong degree heterogeneity and the downward shift of \(q_c^{\mathrm{sim}}\), the transient evolution of $P(\nu,t)$ after quenches remains governed by the same mechanisms.
The examples in Fig.~\ref{fig:quench_networks} use \(q_0=0.4\) and \(q_{\mathrm{st}}=0.995\), or the reverse protocol, so the quench crosses \(q_c^{\mathrm{sim}}\) for both network classes.
Network structure mainly changes the quantitative location of the transition and the relaxation time scales, which are typically shortened in heterogeneous networks because highly connected nodes accelerate the propagation of local ordering.

\section{Periodic rates}\label{sec:periodic}

\subsection{Mean field}

We now consider the response of the system to a periodically varying rate. The
constant-rate results of the previous section provide the natural reference
picture: for \(q<q_c\) the stationary distribution is unimodal, whereas for
\(q>q_c\) it is bimodal. If the rate changes slowly enough, one expects the
distribution to remain close to the instantaneous stationary state
\(P_{\mathrm{st}}(\nu\mid q(t))\). However, when the forcing drives the system across
\(q_c\), the results of Sec.~\ref{sec:quenching} also suggest that the
distribution may pass through the transient W- and M-like morphologies before
reaching the phase preferred by the current value of \(q(t)\). Periodic driving
therefore provides a way of testing both the stability of the unimodal and
bimodal phases and the persistence of the transient shapes under repeated
crossings of the transition.

We use a sinusoidal protocol,
\begin{equation}
  q(t)=q_m+q_a\sin(\omega t),
\end{equation}
where \(q_m\in[0,1]\), \(q_a\ge 0\), \(q_m-q_a\ge 0\), \(q_m+q_a\le 1\), and
\(\omega\ge 0\) is the angular frequency. For \(\omega>0\), the period is
\(T=2\pi/\omega\), and \(T/\Delta t\) is the number of single-node updates
per cycle. In the adiabatic limit, in which the
relaxation of the distribution is much faster than the variation of \(q(t)\), the
evolution is expected to satisfy
\begin{equation}
  P(\nu,t)\simeq P_{\mathrm{st}}(\nu\mid q(t)),
\end{equation}
after a possible initial transient. Away from this limit, the system still
approaches an asymptotic periodic state, but the shape of \(P(\nu,t)\) within
one period can differ strongly from the sequence of instantaneous stationary
distributions.

\begin{figure}[!ht]
  \centering
  \includegraphics[width=.45\textwidth]{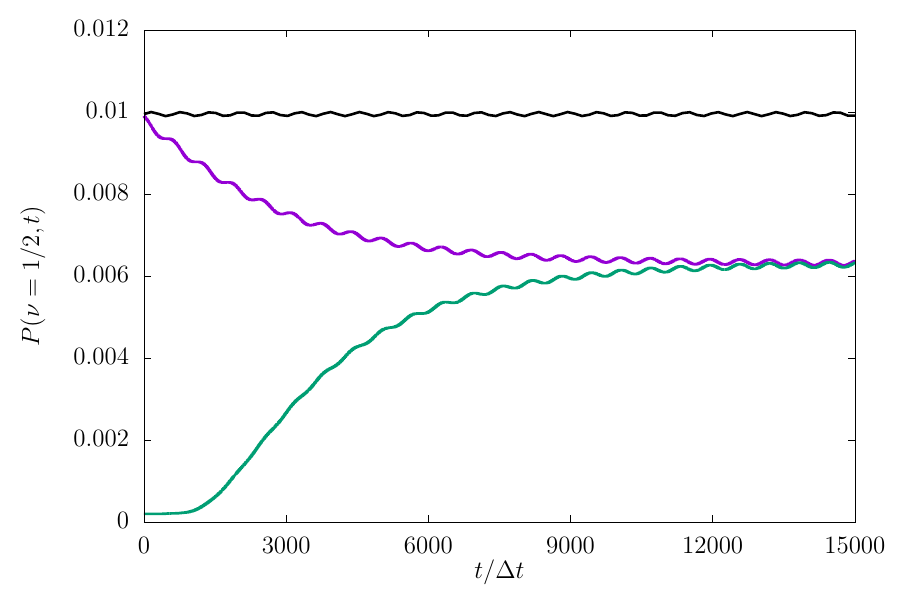}
  \includegraphics[width=.45\textwidth]{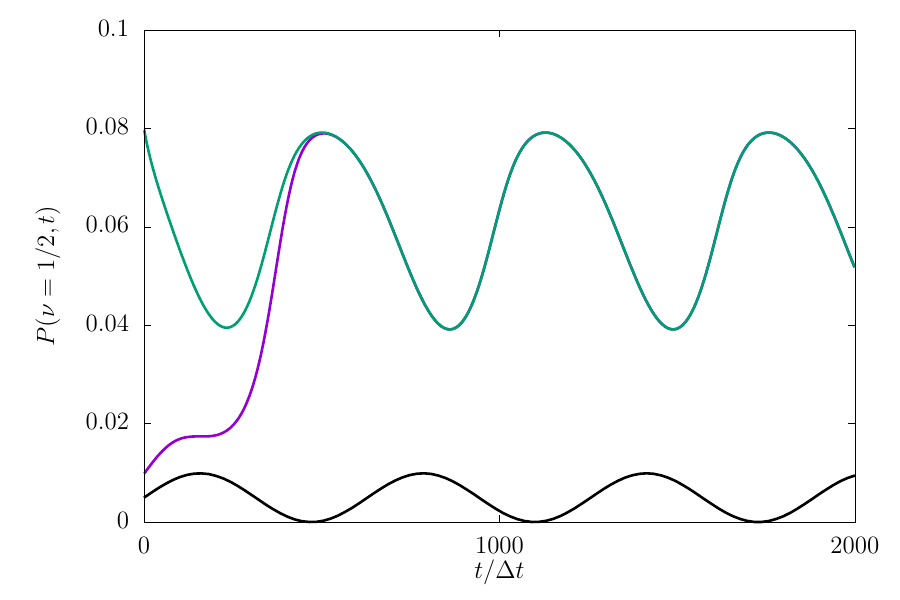}
  \caption{Time evolution of the probability mass \(P(\nu=1/2,t)\) for two different initial conditions and \(N=100\). Left: \(q_m=q_c+(1-q_c)/2\), \(q_a=1-q_m\), and \(\omega=0.01/\Delta t\), so that \(q(t)\in[q_c,1]\). The initial conditions are \(P_{\mathrm{st}}(\nu\mid 1-10^{-4})\) (green) and \(P_{\mathrm{st}}(\nu\mid q_c)\) (purple), and the distribution remains bimodal throughout the evolution. Right: \(q_m=q_c/2\), \(q_a=q_m\), and \(\omega=0.01/\Delta t\), so that \(q(t)\in[0,q_c]\). The initial conditions are \(P_{\mathrm{st}}(\nu\mid 0)\) (green) and \(P_{\mathrm{st}}(\nu\mid q_c)\) (purple), and the distribution remains unimodal throughout the evolution. In both panels the black line shows \(q(t)/N\).}
  \label{fig:2}
\end{figure}

Figure~\ref{fig:2} shows two examples in which the periodic rate remains on a
single side of the critical value. In the left panel, \(q(t)\) is always in the
bimodal region, \(q(t)\ge q_c\). In the right panel, \(q(t)\) is always in the
unimodal region, \(q(t)\le q_c\). We plot \(P(\nu=1/2,t)\), which is a convenient
indicator of the shape of the distribution: it is large when the distribution is
concentrated around the central state and small when the weight is displaced
towards the extremes. In both panels, two different initial stationary
distributions are evolved under the same periodic forcing. The curves initially
depend on the starting distribution, but they converge to the same periodic
trajectory. Thus, when the drive does not cross \(q_c\), the long-time response
is periodic and independent of the initial condition, while the distribution
keeps the phase selected by the instantaneous values of \(q(t)\). The different
lengths of the transients in the two panels reflect the different relaxation
time scales on the two sides of the transition.

\begin{figure}[!ht]
  \centering
  \includegraphics[width=.45\textwidth]{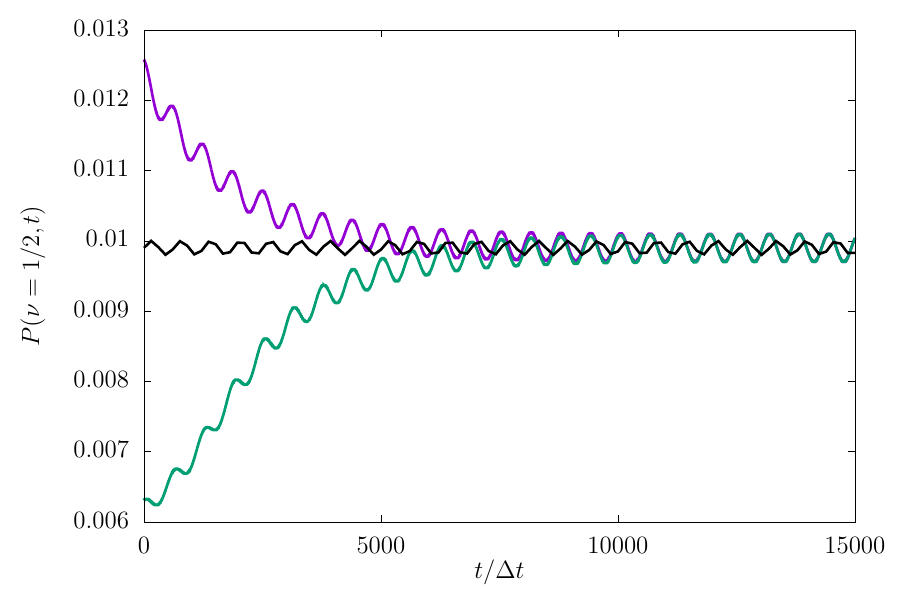} \\
  \includegraphics[width=.45\textwidth]{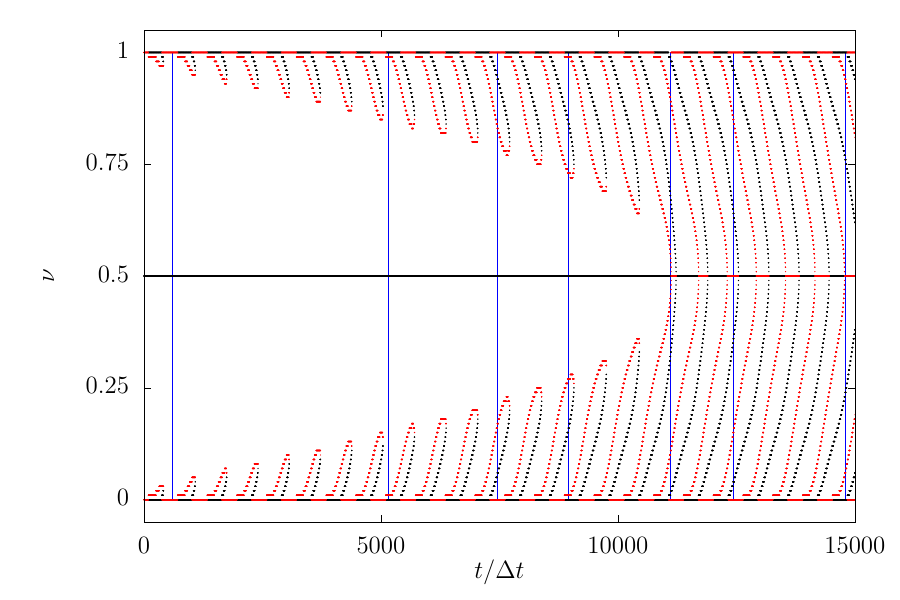}
  \includegraphics[width=.45\textwidth]{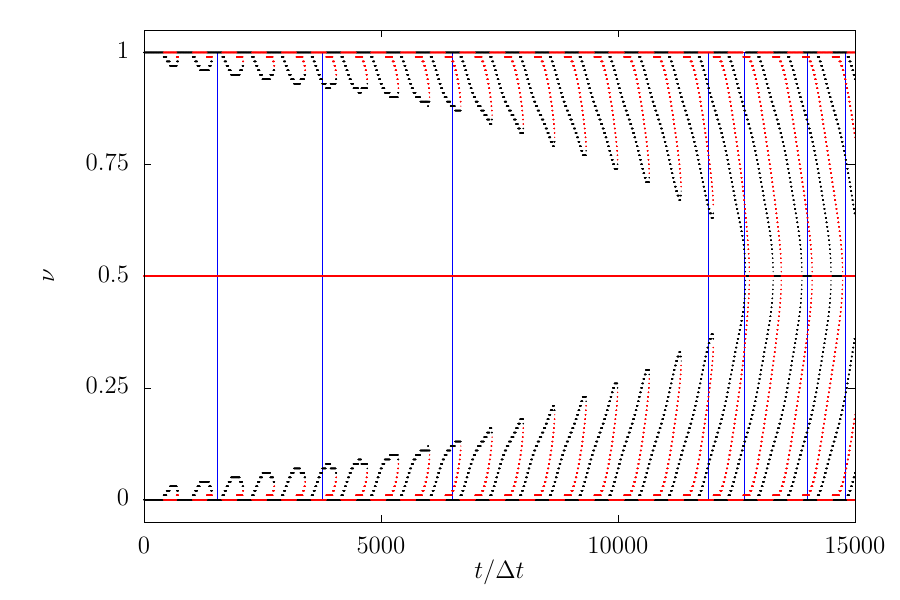}
  \caption{Periodic forcing across the critical value for \(N=100\), \(q_m=q_c\), \(q_a=1-q_c\), and \(\omega=0.01/\Delta t\), so that \(q(t)\in[2q_c-1,1]\). The top panel shows the probability mass \(P(\nu=1/2,t)\) for the initially unimodal preparation \(P_{\mathrm{st}}(\nu\mid q_c-(1-q_c)/2)\) in purple and the initially bimodal preparation \(P_{\mathrm{st}}(\nu\mid q_c+(1-q_c)/2)\) in green. The black line shows \(q(t)/N\). The bottom panels show the positions of the local maxima (black) and minima (red) of \(P(\nu,t)\) for the purple preparation on the left and the green preparation on the right. The vertical lines separate the observed shape regimes. During the initial transient, the left panel shows unimodal, W, MA, WW, MMA, MM, and WV shapes, while the right panel shows bimodal, M, WV, MM, WWV, WW, and WV shapes. After the transient, approximately for \(t>11\cdot 10^3\Delta t\) on the left and \(t>13\cdot 10^3\Delta t\) on the right, both panels follow the cycle \(\mathrm{MA}\to\mathrm{WW}\to\mathrm{WV}\to\mathrm{MM}\to\mathrm{MA}\).}
  \label{fig:3}
\end{figure}

The situation changes when the periodic forcing crosses the critical value.
Figure~\ref{fig:3} uses \(q_m=q_c\) and \(q_a=1-q_c\), so that the drive
oscillates between \(2q_c-1\) and \(1\) and crosses \(q_c\) once in each half
period. The top panel again shows \(P(\nu=1/2,t)\) for two different initial
stationary distributions, one initially on each side of the transition. As in
Fig.~\ref{fig:2}, the two histories converge to the same asymptotic periodic
response, which shows that the long-time state is independent of the initial
condition. The convergence is not immediate, because the drive alternately asks
the system to relax towards unimodal and bimodal stationary shapes, and these
relaxations occur on different time scales.

\begin{figure}[!htbp]
  \centering
  \begin{tabular}{@{}c@{\hspace{0.015\textwidth}}c@{}}
    \includegraphics[width=.47\textwidth,trim=4 8 12 8,clip]{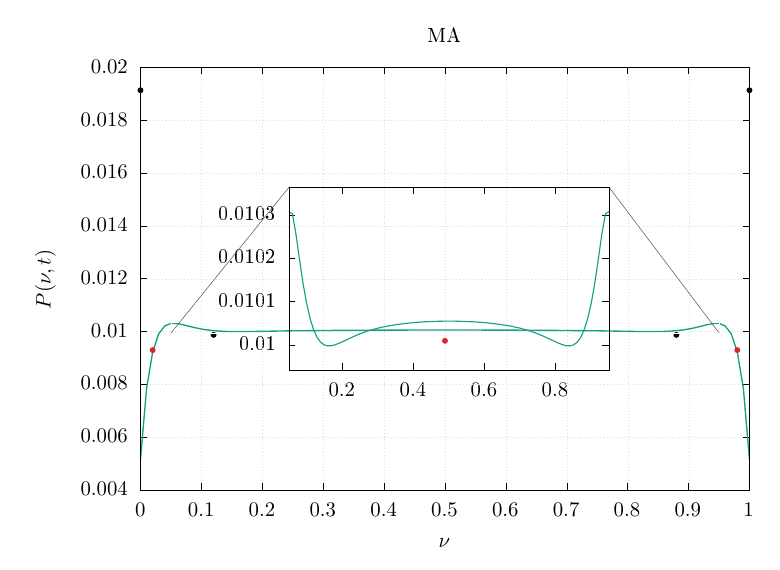} &
    \includegraphics[width=.47\textwidth,trim=4 8 12 8,clip]{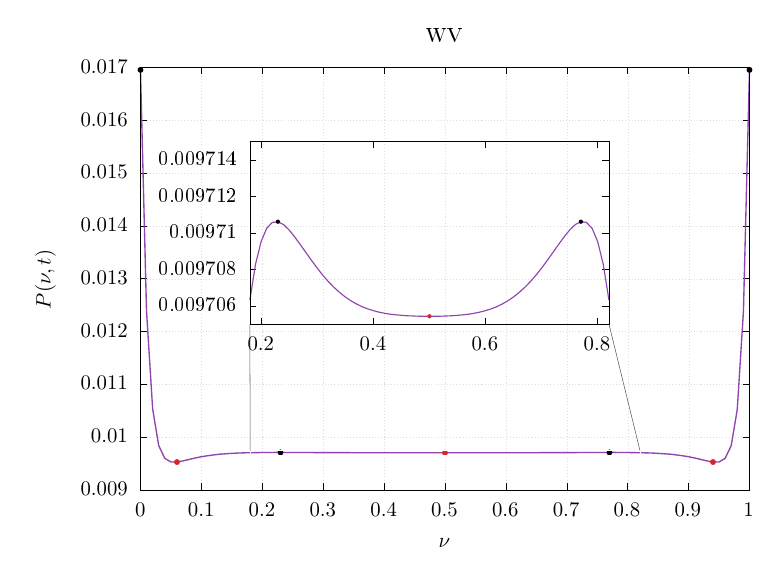} \\
    \includegraphics[width=.47\textwidth,trim=4 8 12 8,clip]{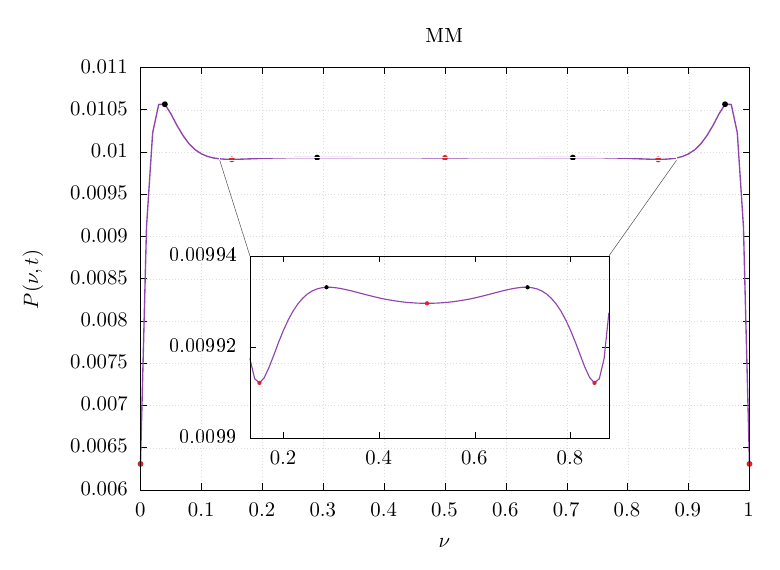} &
    \includegraphics[width=.47\textwidth,trim=4 8 12 8,clip]{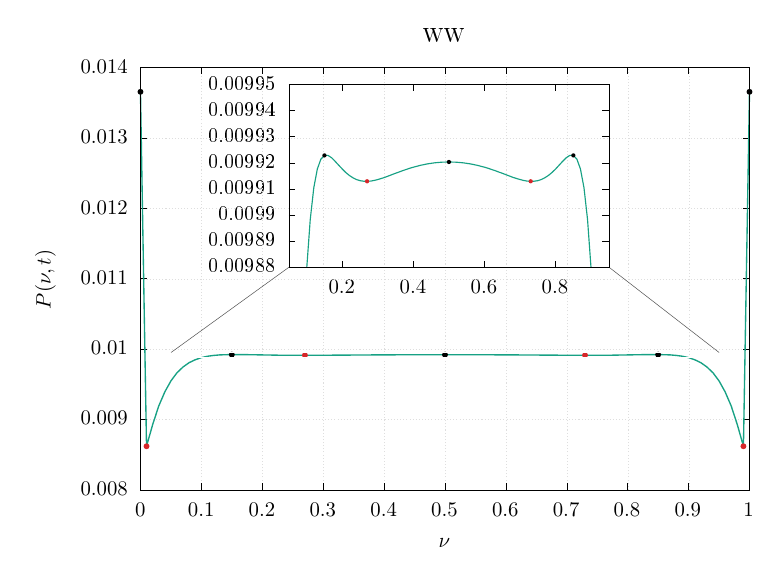} \\
    \includegraphics[width=.47\textwidth,trim=4 8 12 8,clip]{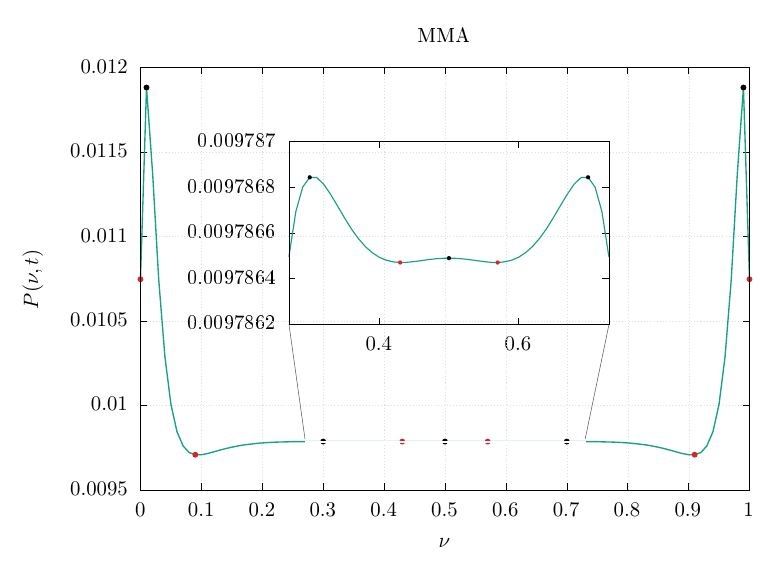} &
    \includegraphics[width=.47\textwidth,trim=4 8 12 8,clip]{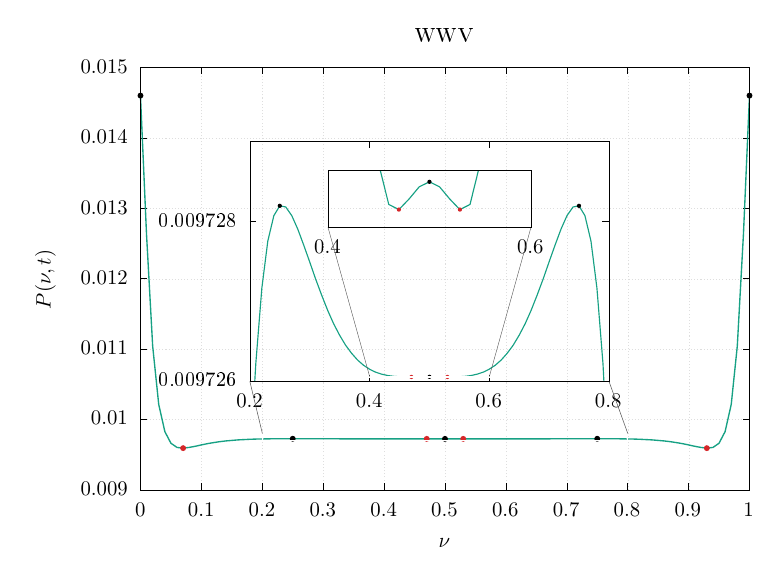}
  \end{tabular}
  \caption{Representative probability masses \(P(\nu,t)\) for the
  higher-order shape regimes appearing during the periodic crossing protocol of
  Fig.~\ref{fig:3}. The left column collects the M-type profiles MA, MM, and
  MMA. The right column collects the W-type profiles WV, WW, and WWV. The
  simpler U, B, W, and M shapes are omitted here because they were already shown
  in the quench results. Black markers indicate local maxima and red markers
  indicate local minima. Insets show enlarged views of nearly flat regions where
  the alternating maxima and minima would otherwise be difficult to distinguish.}
  \label{fig:periodic-shapes}
\end{figure}

The bottom panels of Fig.~\ref{fig:3} show the corresponding positions of the
local maxima and minima of \(P(\nu,t)\). These panels make explicit that the
periodic response is not a simple alternation between the stationary unimodal
and bimodal profiles. Instead, every crossing of \(q_c\) triggers the same type
of shape transitions found after quenches, but now embedded in a cycle. During
the initial transient the precise sequence depends on the initial condition:
starting from the unimodal side, the distribution passes through the sequence
unimodal, W, MA, WW, MMA, MM, and WV, whereas starting from the bimodal side it
passes through bimodal, M, WV, MM, WWV, WW, and WV. Once the periodic regime is
reached, the initial-condition-dependent parts disappear and both trajectories
follow the same cycle, \(\mathrm{MA}\to\mathrm{WW}\to\mathrm{WV}\to\mathrm{MM}\to\mathrm{MA}\). The
short-lived MMA and WWV intervals are therefore transient remnants of the
initial preparation, not part of the asymptotic periodic response. Table
\ref{tab:periodic-shapes} summarizes the number of maxima and minima associated
with each phase label. Representative profiles of the higher-order shapes are
shown in Fig.~\ref{fig:periodic-shapes}; the simpler unimodal, bimodal, W, and M
profiles were already illustrated in the quench dynamics. The notation follows
the same convention throughout: M-type shapes start with a minimum at \(\nu=0\),
whereas W-type shapes start with a maximum at \(\nu=0\).

\begin{table}[!htbp]
  \centering
  \begin{tabular}{c c c}
    \hline
    Phase & Number of maxima & Number of minima \\
    \hline
    U & 1 & 2 \\
    B & 2 & 1 \\
    W & 3 & 2 \\
    M & 2 & 3 \\
    MA & 3 & 4 \\
    WV & 4 & 3 \\
    WW & 5 & 4 \\
    MM & 4 & 5 \\
    MMA & 5 & 6 \\
    WWV & 5 & 4 \\
    \hline
  \end{tabular}
  \caption{Shape labels used in the periodic crossing protocol. The last two
  columns give the number of local maxima and minima of \(P(\nu,t)\), including
  extrema at the boundaries \(\nu=0\) and \(\nu=1\).}
  \label{tab:periodic-shapes}
\end{table}

\begin{figure}[!htbp]
  \centering
  \includegraphics[width=.76\textwidth]{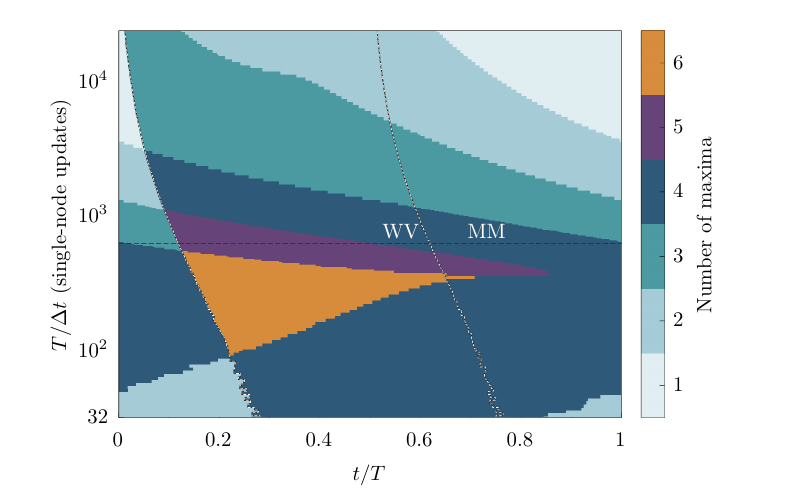}
  \caption{Number of local maxima of \(P(\nu,t)\) in the
  asymptotic periodic state, including one-sided maxima at
  \(\nu=0\) and \(\nu=1\). For \(N=100\), the drive is
  \(q(t)=q_c+(1-q_c)\sin(2\pi t/T)\), with angular frequency
  \(\omega=2\pi/T\). The horizontal axis shows the fraction of the driving
  cycle elapsed, \(t/T\). The vertical axis shows the period in single-node updates,
  \(T/\Delta t\). Colors show the counts for 187 sampled periods with
  \(T/\Delta t\) between 32 and 24000.
  The light dashed contours mark where the endpoints change between
  maxima and minima. The dark horizontal dashed line marks \(T/\Delta t=628\).
  The WV and MM labels identify two four-peak shapes along that row
  (Table~\ref{tab:periodic-shapes}).}
  \label{fig:periodic-peak-count}
\end{figure}

To test how this sequence depends on frequency, we kept \(N=100\),
\(q_m=q_c\), and \(q_a=1-q_c\) fixed and sampled periods \(T\) that
span an integer number of single-node updates. For each such period,
we computed the probability
distribution that returns to itself after one full cycle of the drive.
Starting from this distribution, we applied the single-update transition
matrix at each step and counted the local maxima of the distribution
at every step of the cycle (Fig.~\ref{fig:periodic-peak-count}). At \(T/\Delta t=628\), close to the
period used in Fig.~\ref{fig:3}, the distribution passes through four
distinct shapes with three different peak counts. In particular, both
WV and MM have four maxima. At \(t/T\simeq0.62\), the endpoints change
from maxima (WV) to minima (MM). The endpoint contour marks this
transition within a single color band. The five-peak WW profile
occupies \(39\%\) of the cycle. Shorter sampled periods can yield up to
six maxima, whereas at \(T/\Delta t=4000\) the distribution has at most three.
Figure~\ref{fig:periodic-shapes} shows examples of how shallow the
interior peaks can be. In the five-peak profiles at \(T/\Delta t=628\), the
weakest peak rises by at most \(0.023\%\) of the mean bin probability
above its higher neighboring minimum. The peak count therefore
includes small undulations in nearly flat parts of the distribution.

The intermediate shapes do not disappear at a finite driving period
in the slow-driving regime. Even when \(q(t)\) changes very slowly,
the boundary of the distribution responds before its center. After
each crossing of \(q_c\), this delay leaves an interval in which the
profile is neither U nor B. For the \(N=100\) protocol in
Fig.~\ref{fig:periodic-peak-count}, the separation spans approximately
a fixed, nonzero number of updates as \(T\) grows. A full cycle spans
\(T/\Delta t\) updates, so the fraction of the cycle occupied by the
intermediate shapes decreases as \(\Delta t/T\), or as \(1/T\) at
fixed \(\Delta t\). The intervals therefore narrow on the normalized time axis
\(t/T\). The U/B sequence is recovered in the limit
\(T\to\infty\). \ref{app:slow-driving-shapes} gives the
slow-driving calculation.

\subsection{Results for some complex networks}

\begin{figure}[!ht]
  \centering
  \includegraphics[width=.45\textwidth]{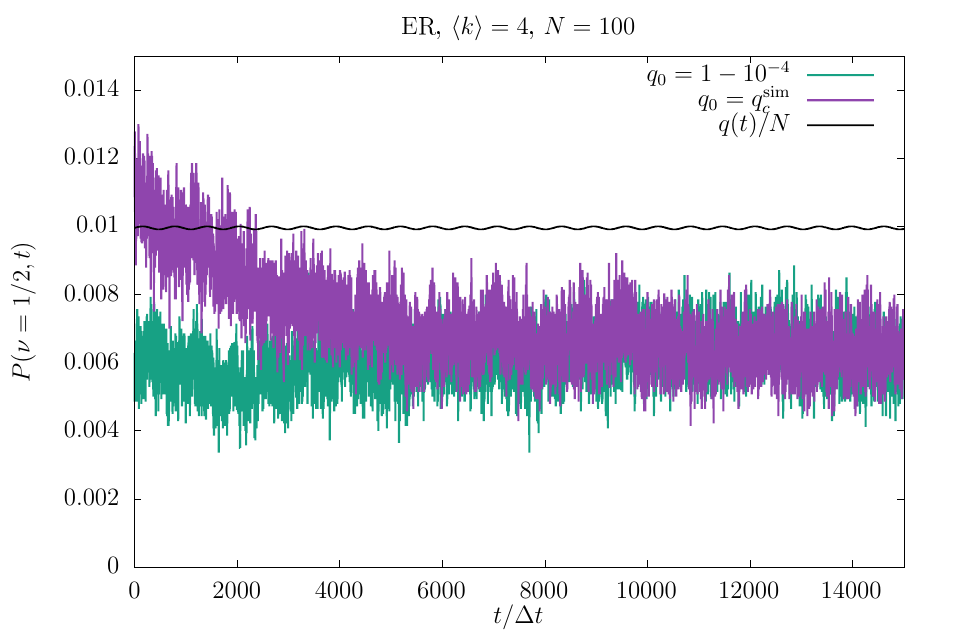}
  \includegraphics[width=.45\textwidth]{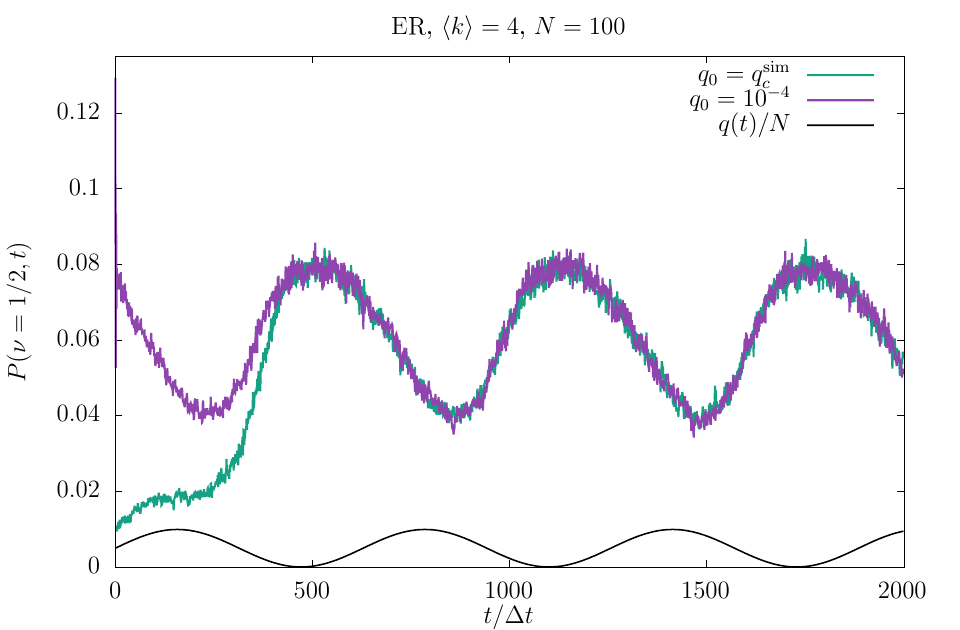}\\
  \includegraphics[width=.45\textwidth]{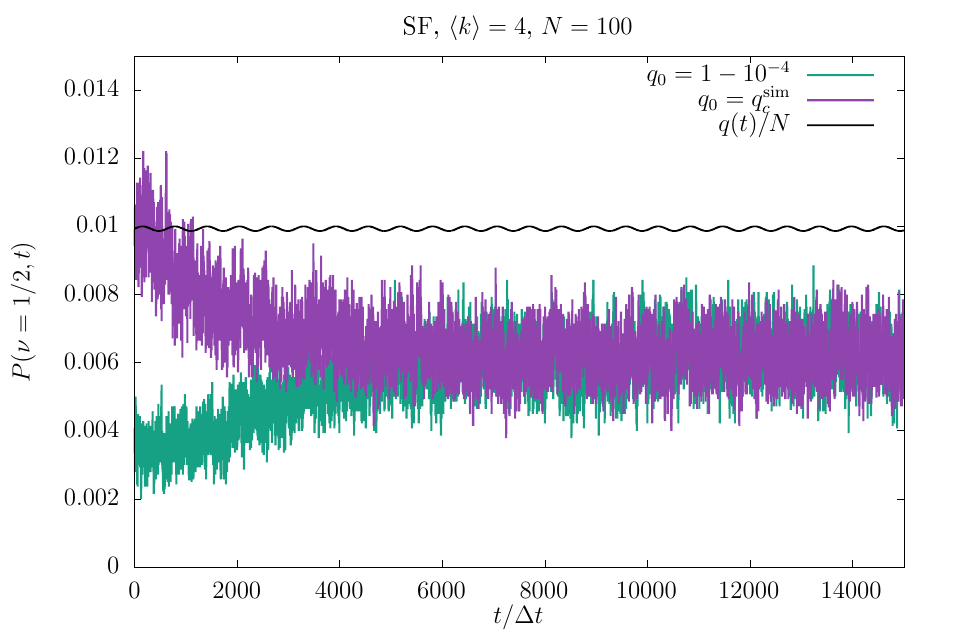}
  \includegraphics[width=.45\textwidth]{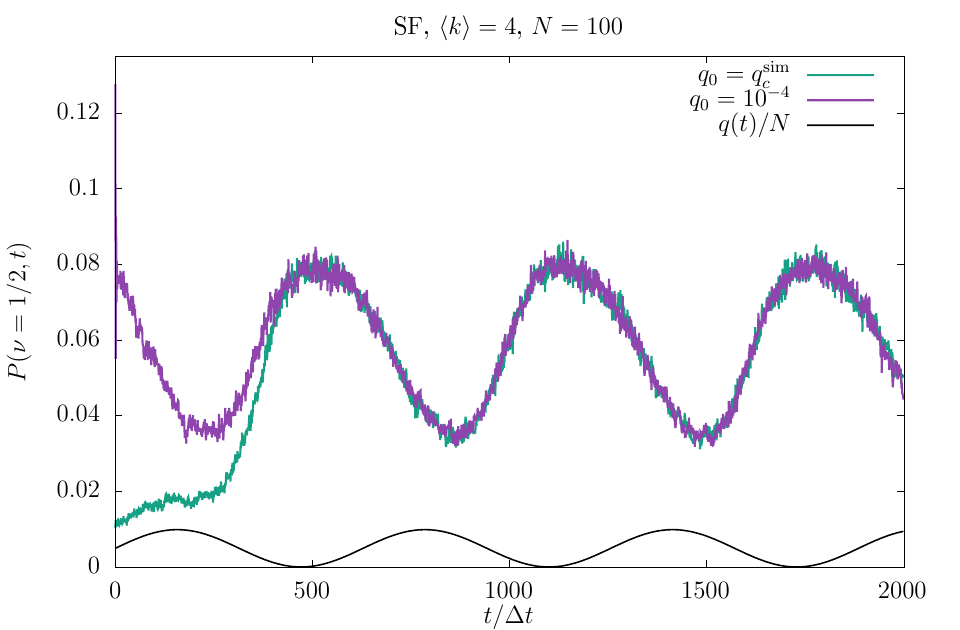}
  \caption{Time evolution of the probability mass \(P(\nu=1/2,t)\) for the same one-sided periodic protocols as in Fig.~\ref{fig:2}, now on complex networks with \(N=100\) and mean degree close to \(4\). The upper row corresponds to Erd\H{o}s--R\'enyi networks and the lower row to scale-free networks. In each row, \(q_c^{\mathrm{sim}}\) denotes the calibrated critical value of that network ensemble: \(q_c^{\mathrm{sim}}=0.991178\) for ER networks and \(q_c^{\mathrm{sim}}=0.986336\) for SF networks. Left column: \(q_m=q_c^{\mathrm{sim}}+(1-q_c^{\mathrm{sim}})/2\), \(q_a=1-q_m\), and \(q(t)\in[q_c^{\mathrm{sim}},1]\), with \(q_0=1-10^{-4}\) (green) and \(q_0=q_c^{\mathrm{sim}}\) (purple). Right column: \(q_m=q_c^{\mathrm{sim}}/2\), \(q_a=q_m\), and \(q(t)\in[0,q_c^{\mathrm{sim}}]\), with \(q_0=q_c^{\mathrm{sim}}\) (green) and \(q_0=10^{-4}\) (purple). In all panels \(\omega=0.01/\Delta t\), the black line shows \(q(t)/N\), and we use 200 MC histories per network. Each history starts with \(5000\) elementary updates at \(q_0\) before the drive begins.}
  \label{fig:periodic-networks}
\end{figure}

The same one-sided periodic protocols were simulated on ER and SF networks to test
whether the finite-connectivity dynamics preserves the fully connected response.
For each topology we used the calibrated network critical value reported in
~\ref{app:network-qc}, \(q_c^{\rm sim}=0.991178\) for ER networks and
\(q_c^{\rm sim}=0.986336\) for SF networks, when setting the offset and
amplitude of \(q(t)\). Figure~\ref{fig:periodic-networks} shows that the
qualitative behavior is unchanged: the two initial preparations converge to a
common periodic trajectory when the drive stays on either side of the transition,
although the network topology changes the amplitude and relaxation scale of
\(P(\nu=1/2,t)\).

\newpage

\section{Memory effects}\label{sec:memory}
The Kovacs effect was first observed in polymer glasses~\cite{kovacs1963glass}. It has since been analyzed within the master-equation framework~\cite{prados2010kovacs} and extended to other systems~\cite{plata2017kovacs,prados2014kovacs}. Here we use the exact mean-field moment equations to examine the Kovacs response to a three-step protocol in the imitation probability:
\begin{equation}
  q(t)=
  \begin{cases}
    q_0, & t<0,\\
    q_1, & 0\le t<t_w,\\
    q_2, & t\ge t_w.
  \end{cases}
\end{equation}
The system is initially prepared in the stationary distribution \(P_{\mathrm{st}}(\nu\mid q_0)\). It is then aged at \(q_1\) up to the waiting time \(t_w\), and finally brought to \(q_2\). The value of \(q_2\) is chosen so that a selected observable has, at \(t_w\), the same value as in the stationary state associated with \(q_2\). If the subsequent evolution of that observable is not stationary, the system retains information about the previous stage of the protocol even though its instantaneous value has been matched.

\subsection{Mean field}

The symmetry \(P(\nu,t)=P(1-\nu,t)\) makes the variance \(\mu_2\)
and the fourth central moment \(\mu_4\) the first two nontrivial moments.
Let \(u=t-t_w\) be the time elapsed since the final switch. For \(u\ge0\),
define
\begin{equation}
  \delta\mu_n(u)=\mu_n(t_w+u)-\mu_{n,\mathrm{st}}(q_2),
  \qquad n\in\{2,4\}.
\end{equation}
The stationary moments are
\begin{align}
  \mu_{2,\mathrm{st}}(q)&=\frac{2-q}{4[q+2N(1-q)]},\\
  \mu_{4,\mathrm{st}}(q)&=-\frac{(2-q)/(2N^4\Delta t)+c(q)\mu_{2,\mathrm{st}}(q)}{b(q)},
\end{align}
where \(b(q)\) and \(c(q)\) are given below.
From Eqs.~\eqref{eq:mueven} and \eqref{eq:ecmu2}, the exact
single-update equations after the final switch are
\begin{align}
  \partial_u\delta\mu_2(u)&=a\,\delta\mu_2(u),
  \label{eq:kovacs-recurrence}\\
  \partial_u\delta\mu_4(u)&=b\,\delta\mu_4(u)+c\,\delta\mu_2(u),
  \label{eq:kovacs-recurrence2}
\end{align}
where \(\partial_u\) denotes the forward difference in \(u\), as defined
for \(t\) in Sec.~\ref{sec:model}, and
\(a=a(q_2)\), \(b=b(q_2)\), and \(c=c(q_2)\), with
\begin{align}
  a(q)&=-\frac{4(1-q)}{N\Delta t}-\frac{2q}{N^2\Delta t},\\
  b(q)&=-\frac{8(1-q)}{N\Delta t}-\frac{12q}{N^2\Delta t},\\
  c(q)&=\frac{3(2-q)}{N^2\Delta t}
        -\frac{8(1-q)}{N^3\Delta t}-\frac{2q}{N^4\Delta t}.
\end{align}

\begin{figure}[!ht]
  \centering
  \includegraphics[width=.45\textwidth]{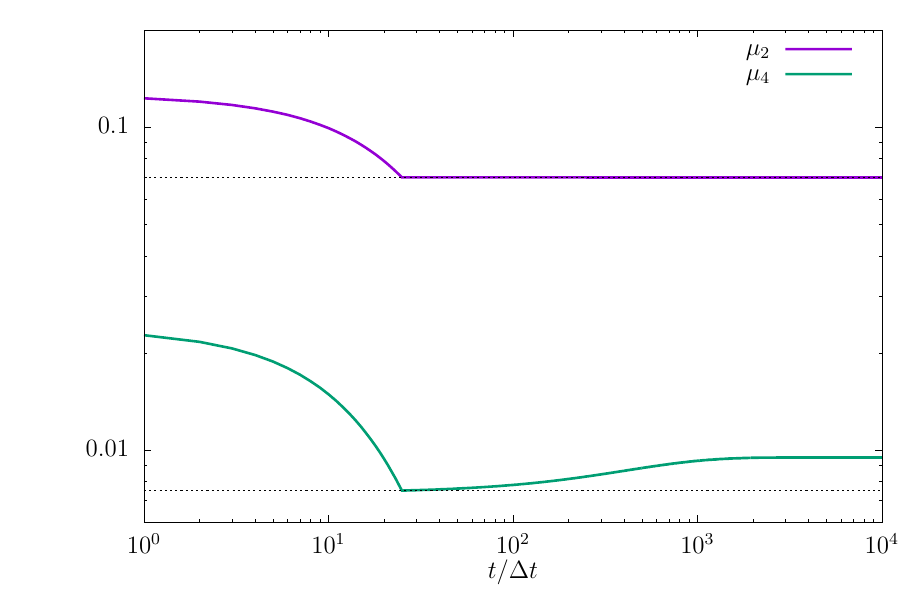}
  \includegraphics[width=.45\textwidth]{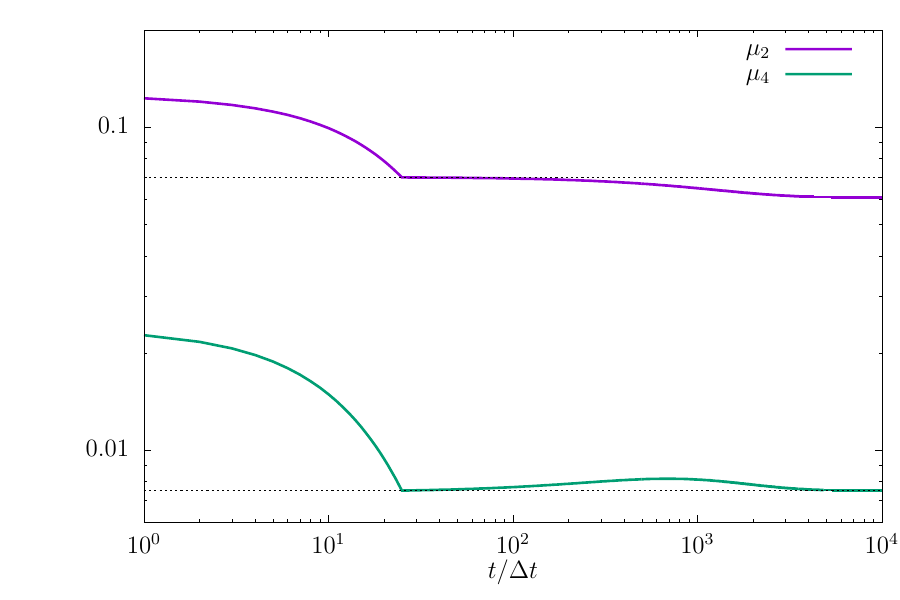}
  \caption{Mean-field Kovacs protocol for \(N=100\). The system
    starts from \(P_{\mathrm{st}}(\nu\mid q_0)\), with \(q_0=0.995\), evolves
    at \(q_1=0.4\) up to \(t_w=25\Delta t\), and then switches to
    \(q_2\). The curves show the variance \(\mu_2\)
    (purple) and fourth central moment \(\mu_4\) (green) throughout
    the protocol. The horizontal axis is \(t/\Delta t\), measured
    from the first quench. Left, \(q_2=0.986839155075346\) matches
    \(\mu_2(t_w)\) to \(\mu_{2,\mathrm{st}}(q_2)\), so the variance stays
    constant after the final switch while \(\mu_4\) relaxes.
    Right, \(q_2=0.983984815517263\) matches \(\mu_4(t_w)\) to
    \(\mu_{4,\mathrm{st}}(q_2)\), and the fourth moment develops a hump
    described by Eq.~\eqref{eq:kovacs-exact-hump}.}
  \label{fig:4}
\end{figure}

When the variance is matched, \(\delta\mu_2(0)=0\), and
Eq.~\eqref{eq:kovacs-recurrence} keeps the variance at its stationary
value. The fourth moment can still relax if \(\delta\mu_4(0)\ne0\),
as in the left panel of Fig.~\ref{fig:4}.

When the fourth moment is matched, \(\delta\mu_4(0)=0\). To estimate
the hump analytically, we use a continuous-time approximation, replacing
the forward difference \(\partial_u\) by the ordinary derivative \(d/du\).
Substituting
\(\delta\mu_2(u)=\delta\mu_2(0)e^{au}\) into the resulting equation for
the fourth moment gives
\begin{equation}
  \label{eq:kovacs-exact-hump}
  \delta\mu_4(u)\simeq \delta\mu_2(0)c\,\frac{e^{au}-e^{bu}}{a-b}.
\end{equation}
For \(N\ge4\) and \(0\le q_2\le1\), \(c>0\), so an excess variance
at the switch gives a positive hump and a variance deficit gives a dip.
For \(\delta\mu_2(0)\ne0\), the extremum in this approximation occurs at
\begin{equation}
  \label{eq:kovacs-peak-update}
  u_{\mathrm{peak}}=\frac{\ln|a/b|}{b-a}.
\end{equation}
Its signed height is given by Eq.~\eqref{eq:kovacs-exact-hump} evaluated
at \(u_{\mathrm{peak}}\).

For the fourth-moment match in Fig.~\ref{fig:4}, \(N=100\),
\(q_0=0.995\), \(q_1=0.4\), and \(t_w=25\Delta t\).
At the matched \(q_2\simeq0.983985\), the variance exceeds its
stationary value by \(0.0093243\). The continuous-time approximation
predicts \(u_{\mathrm{peak}}/\Delta t\simeq663.8\). The discrete
curve peaks \(663\) updates after the final switch, at \(t/\Delta t=688\)
on the plotted axis. Its height is
\(\delta\mu_4(663\Delta t)\simeq6.62\times10^{-4}\), or \(8.82\%\)
above \(\mu_{4,\mathrm{st}}(q_2)\).

\subsection{Results for some complex networks}

The mean-field result relies on the closed hierarchy for the moments. On a complex network this closure is no longer available, because the transition rates depend on the local neighbourhood of the updated node. We therefore test the same protocol numerically on Erd\H{o}s--R\'enyi (ER) and scale-free (SF) networks. The state variable remains the global fraction \(\nu\) of agents in one of the two states, and we monitor the central moments \(\mu_2=\langle(\nu-1/2)^2\rangle\) and \(\mu_4=\langle(\nu-1/2)^4\rangle\).

The value of \(q_2\) is calibrated separately for each network ensemble and for each matched observable. For a given topology we first prepare the system at \(q_0=0.995\), age it at \(q_1=0.4\), and measure the target value of either \(\mu_2(t_w)\) or \(\mu_4(t_w)\). We then perform independent constant-\(q\) simulations on the same class of networks, estimate the stationary values \(\mu_{2,\mathrm{st}}^{\mathrm{net}}(q)\) and \(\mu_{4,\mathrm{st}}^{\mathrm{net}}(q)\), and interpolate in \(q\) to find the value \(q_2\) for which the selected stationary moment matches the aged value at \(t_w\). This empirical calibration is necessary because the mean-field expressions for the stationary moments do not apply on heterogeneous networks.

\begin{figure}[!ht]
  \centering
  \includegraphics[width=.95\textwidth]{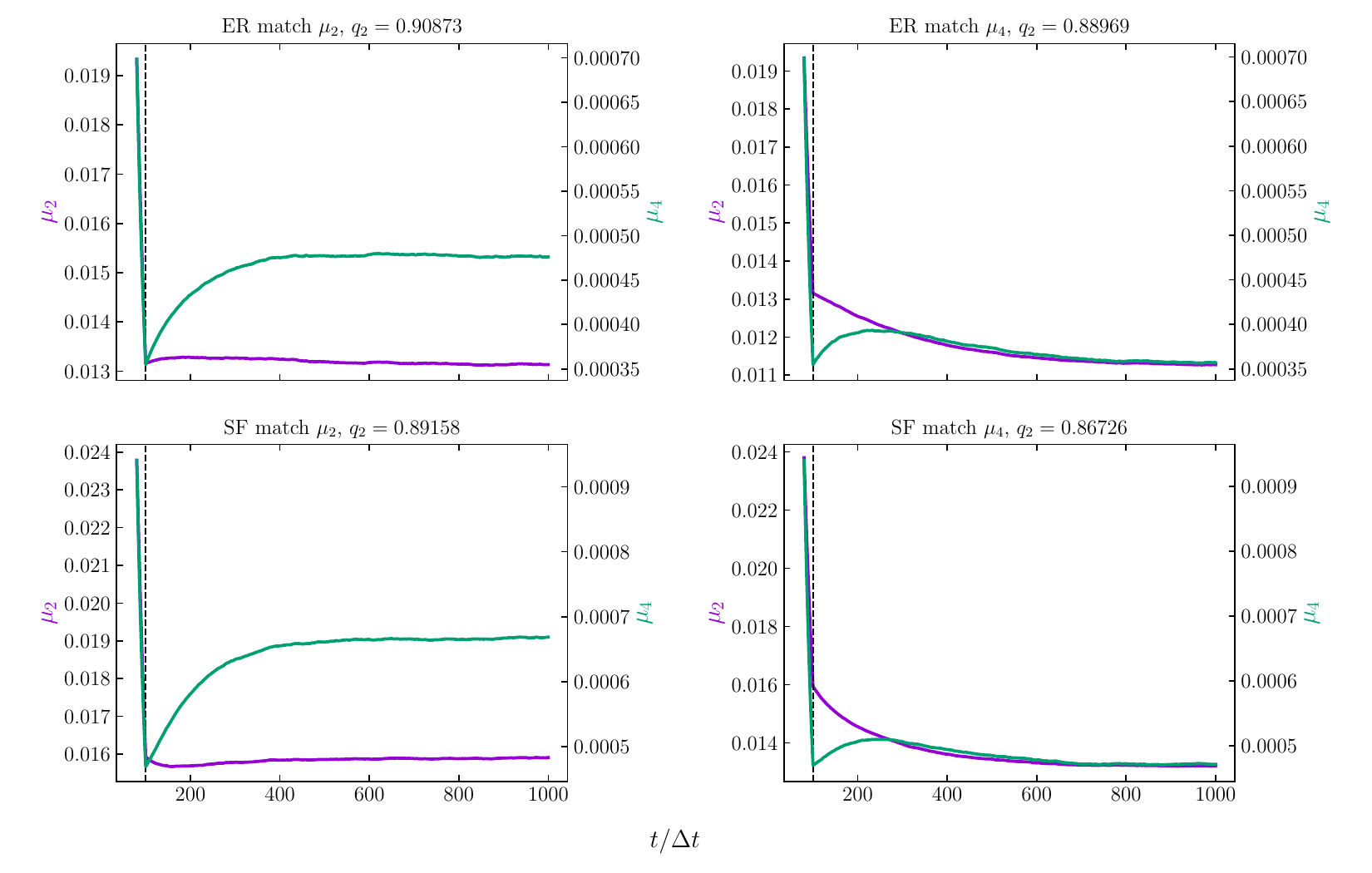}
  \caption{Kovacs protocol on complex networks. The system is prepared at \(q_0=0.995\), aged at \(q_1=0.4\) up to \(t_w/\Delta t=100\), and then switched to a calibrated value \(q_2\). The panels show a post-switch zoom of the second moment \(\mu_2\) (purple, left axis) and the fourth moment \(\mu_4\) (green, right axis). The upper row corresponds to ER networks and the lower row to SF networks, both with \(N=100\) and mean degree close to \(4\). In the left column \(q_2\) is chosen to match \(\mu_2(t_w)\) to the stationary value measured numerically on the corresponding network ensemble; in the right column \(q_2\) is chosen to match \(\mu_4(t_w)\).}
  \label{fig:network-kovacs}
\end{figure}

Figure~\ref{fig:network-kovacs} shows the resulting post-switch dynamics for \(N=100\), \(\langle k\rangle=4\), and \(t_w/\Delta t=100\). We use \(10^4\) dynamical histories per network. The calibrated values are \(q_2=0.9087297\) and \(q_2=0.8896909\) for ER networks when matching \(\mu_2\) and \(\mu_4\), respectively, and \(q_2=0.8915798\) and \(q_2=0.8672621\) for SF networks. In both topologies the fourth moment exhibits a clear Kovacs-like hump after the final jump. The relative height of the hump is approximately \(11\%\) in the ER case and \(9\%\) in the SF case.

The response of \(\mu_2\) is much weaker, but it is not forced to vanish exactly on a network. In the complete graph, matching \(\mu_2(t_w)=\mu_{2,\mathrm{st}}(q_2)\) makes the right-hand side of the closed equation \eqref{eq:ecmu2} equal to zero. On a heterogeneous network we perform the matching with the stationary value measured in independent constant-\(q\) calibration runs, not with a mean-field expression. Nevertheless, this numerical matching still fixes only one scalar quantity, the global variance. As shown in \ref{app:network-mu2}, the time derivative of \(\mu_2\) on a network is not a function of \(\mu_2\) alone: it also depends on the degree-weighted magnetization, the density of active links, and the associated correlations. Therefore an aged state may have the same global variance as the calibrated stationary state at \(q_2\), while still having non-stationary network correlations. These hidden variables can generate a small post-switch excursion of \(\mu_2\). Interestingly, in the variance-matched protocols, \(\mu_2\) shows a small upward excursion (standard Kovacs effect) on ER networks and a small downward excursion (anomalous Kovacs effect) on SF networks. In our data this effect remains at the percent level, whereas the fourth-moment hump is an order of magnitude larger. Thus the network simulations support the same physical conclusion as the mean-field analysis: memory is most clearly encoded in higher-order information about the distribution \(P(\nu,t)\), with only a weak residual signature in the variance due to network correlations.

\section{Conclusions}\label{sec:conclusions}

We have studied the noisy voter model with a time-dependent imitation probability \(q(t)\), focusing on the full probability mass function \(P(\nu,t)\) of the fraction \(0\le\nu\le1\) of agents in one of the two states. Even though the microscopic dynamics is Markovian and involves only two states, time-dependent rates generate a rich transient phenomenology that is not visible from the stationary phase diagram alone.

For quenches across the critical value \(q_c\), the system does not evolve directly between the stationary unimodal and bimodal regimes. Instead, the probability mass function passes through characteristic intermediate morphologies. The transition from the unimodal to the bimodal regime proceeds through W-type profiles, in which the weight at the extreme values of \(\nu\) progressively grows, whereas the reverse transition proceeds through M-type profiles and is much faster. This asymmetry follows from the different relaxation scales of the two target regimes: disordering dynamics driven by spontaneous flips is fast, while the buildup of quasi-consensus close to \(q\simeq 1\) is slowed down by diffusion and finite-size effects.

Under periodic modulation of \(q(t)\), the system converges to an asymptotic periodic state. When the modulation crosses \(q_c\), this periodic state is not a simple alternation of instantaneous stationary distributions, but a cycle of transient shapes inherited from the quench dynamics. The sequence of extrema of \(P(\nu,t)\) provides a compact way of classifying these regimes and shows that the full distribution carries information that low-order observables may miss. For the complete-graph protocol studied here, shapes beyond the unimodal and bimodal classes persist at every sufficiently large finite period \(T\). Near each crossing, the boundary and center respond a finite number of updates apart, so the fraction of the cycle occupied by these shapes decreases as \(1/T\) at fixed \(\Delta t\) and vanishes in the adiabatic limit.

The Kovacs protocol demonstrates that the time-dependent NVM can display memory effects in a particularly transparent form and that the memory of the system's history depends on the observable under consideration. On a complete graph, the variance \(\mu_2(t)\) obeys a closed evolution equation and remains constant after being matched to its stationary value. The fourth central moment \(\mu_4(t)\), however, remains coupled to the variance and exhibits a Kovacs hump when matched to its own stationary value. This coupling allows us to obtain analytical predictions for the amplitude and position of the hump, illustrating how memory can remain hidden in higher-order moments of the distribution even when lower-order observables have reached their stationary values.

Finally, Monte Carlo simulations on Erd\H{o}s--R\'enyi and scale-free networks show that the main qualitative features of the fully connected model persist under more realistic interaction patterns. Quenches across the transition produce the same intermediate W- and M-shaped distributions. Under periodic driving confined to either side of the transition, different initial conditions converge to a common periodic response, although its amplitude and relaxation time depend on the network structure. The fourth-moment Kovacs hump also persists in both topologies. Interestingly, the absence of a closed evolution equation for the variance on complex networks allows memory effects to appear already at the level of the second moment. We observe a weak standard Kovacs effect on Erd\H{o}s--R\'enyi networks and an anomalous one on scale-free networks, suggesting that network topology can influence even the sign of the memory response.

These results show that time-dependent noisy voter dynamics provides a minimal setting in which transient shape transitions, periodic responses, and hidden higher-order memory can be analysed within a unified framework.

\ack We acknowledge the financial support from Grants No. PID2023-151960NA-I00 and 
PID2024-156352NB-I00 funded by MCIU/AEI/10.13039/
501100011033/ and by ERDF/EU.

\appendix

\section{Symmetry properties of the master equation}
\label{app:symmetry}

Using the master equation \eqref{eq:master2} for \(t=t_0\),
\begin{eqnarray}
  \label{eq:masterbis}
  \frac{1}{\Delta t}P(\nu,t_0+\Delta t)=\frac{1}{\Delta t}P(\nu,t_0)&+&\pi^-(\nu+1/N,t_0)P(\nu+1/N,t_0)\nonumber \\ &+&\pi^+(\nu-1/N,t_0)P(\nu-1/N,t_0)\nonumber \\ &-&[\pi^-(\nu,t_0)+\pi^+(\nu,t_0)]P(\nu,t_0)
\end{eqnarray}
we obtain, replacing \(\nu\) by \(1-\nu\), 
\begingroup\scriptsize
\begin{eqnarray}
  \frac{1}{\Delta t}P(1-\nu,t_0+\Delta t)&=&  \frac{1}{\Delta t}P(1-\nu,t_0)+\pi^-(1-\nu+1/N,t_0)P(1-\nu+1/N,t_0)\nonumber \\ &&+\pi^+(1-\nu-1/N,t_0)P(1-\nu-1/N,t_0)\nonumber \\ &&-[\pi^-(1-\nu,t_0)+\pi^+(1-\nu,t_0)]P(1-\nu,t_0).
\end{eqnarray}
\endgroup
Assuming \(P\) verifies Eq.~\eqref{eq:symm} for \(t=t_0\) (initial condition), then the previous expression becomes
\begin{eqnarray}
    \frac{1}{\Delta t}P(1-\nu,t_0+\Delta t)&=&  \frac{1}{\Delta t}P(\nu,t_0)+\pi^-(1-\nu+1/N,t_0)P(\nu-1/N,t_0)\nonumber \\ &&+\pi^+(1-\nu-1/N,t_0)P(\nu+1/N,t_0)\nonumber \\ &&-[\pi^-(1-\nu,t_0)+\pi^+(1-\nu,t_0)]P(\nu,t_0).
\end{eqnarray}
Finally, using the rate properties \eqref{eq:pisymm}, the rhs of the previous equation becomes the rhs of Eq.~\eqref{eq:masterbis}, hence
\begin{equation}
  P(1-\nu,t_0+\Delta t)=P(\nu,t_0+\Delta t).
\end{equation}
Since the previous procedure can be repeated any number of times, we obtain Eq.~\eqref{eq:symm}.

\section{Moment equations}
\label{app:moments}

We define the moments \(\mu_n\) of \(P\) as 
\begin{equation}
  \mu_n(t)=\mean{(\nu-1/2)^n}=\sum_{\nu} (\nu-1/2)^n P(\nu,t),
\end{equation}
where \(\mean{\,}\) denotes an average, as given by last equality. Note that, for \(n=0\), the normalization condition gives
\begin{equation}
  \mu_0(t)=1.
\end{equation}

Multiplying Eq.~\eqref{eq:master2} by \((\nu-1/2)^n\) and summing over all values of \(\nu\) we get
\begin{eqnarray}
  \partial_t \mu_n(t)&=&\sum_\nu (\nu-1/2)^n\left\{(E^+-1)[\pi^-(\nu,t)P(\nu,t)]\right.\\ && \left.+(E^--1)[\pi^+(\nu,t)P(\nu,t)]\right\}\nonumber \\ &=& \mean{\left[(\nu-1/2-1/N)^n-(\nu-1/2)^n\right]\pi^-(\nu,t)}\nonumber \\  &&\qquad +\mean{\left[(\nu-1/2+1/N)^n-(\nu-1/2)^n\right]\pi^+(\nu,t)}\\ &=&\sum_{k=0}^{n-1}\frac{n!}{k!(n-k)!}\frac{\mean{(\nu-1/2)^k[\pi^+(\nu,t)+(-1)^{n-k}\pi^-(\nu,t)]}}{N^{n-k}}. \label{eq:mulast}
\end{eqnarray}
Here \(\partial_t\) denotes the forward difference defined in Sec.~\ref{sec:model}. Last equality \eqref{eq:mulast} is valid for \(n\ge 1\). For \(n=0\), we have \(\partial_t \mu_0=0\), which is consistent with the time-independent normalization condition \(\mu_0=1\).

The moment equation \eqref{eq:mulast} can be written in a more suggestive way by distinguishing between odd and even moments. In doing so, it is useful to take into account, from Eqs.~\eqref{eq:pimas} and \eqref{eq:pimen} for the rates, that
\begin{eqnarray}
  && \pi^+(\nu,t)-\pi^-(\nu,t)=-\frac{2}{\Delta t}[1-q(t)](\nu-1/2), \\
  && \pi^+(\nu,t)+\pi^-(\nu,t)=\frac{2}{\Delta t}\left[\frac{2-q(t)}{4}-q(t)(\nu-1/2)^2\right].
\end{eqnarray}

For odd \(n\), Eq.~\eqref{eq:mulast} for \(\mu_n\) can be written as
\begin{eqnarray}
  \label{eq:muodd}
  \partial_t \mu_n=\frac{2}{\Delta t}&&\left[-\frac{1}{N^{n}}(1-q)\mu_1\right.\nonumber \\ && +\frac{n}{N^{n-1}}\left(\frac{2-q}{4}\mu_1-q\mu_3\right)-\frac{n(n-1)}{2N^{n-2}}(1-q)\mu_3 \nonumber \\ && +\dots \nonumber \\ && \left.+\frac{n(n-1)}{2N^{2}}\left(\frac{2-q}{4}\mu_{n-2}-q\mu_n\right)-\frac{n}{N}(1-q)\mu_n\right].
\end{eqnarray}
The notation has been simplified by removing the explicit dependence on time of \(\mu\) and \(q\). We note that Eq.~\eqref{eq:muodd} involves odd moments of the same order or smaller than \(\mu_n\). This property is also verified for the even moments.

For even \(n\), the moment equation is
\begin{eqnarray}
  \label{eq:mueven}
    \partial_t \mu_n=\frac{2}{\Delta t}&&\left[\frac{1}{N^{n}}\left(\frac{2-q}{4}-q\mu_2\right)-\frac{n}{N^{n-1}}(1-q)\mu_2 \right. \nonumber \\ && +\dots \nonumber \\ && \left.+\frac{n(n-1)}{2N^{2}}\left(\frac{2-q}{4}\mu_{n-2}-q\mu_n\right)-\frac{n}{N}(1-q)\mu_n\right],
\end{eqnarray}

\subsection{Odd moments} Let us analyse the odd equation in more detail. For the first moment, \(n=1\),
\begin{equation}
  \label{eq:eqmu1}
  \partial_t \mu_1(t)=-\frac{2}{N\Delta t}[1-q(t)]\mu_1(t),
\end{equation}
which is a closed equation for \(\mu_1\). Its solution reads
\begin{equation}
  \label{eq:solmu1}
  \mu_1(t)=\prod_{0\le s<t}\left\{1-\frac{2[1-q(s)]}{N}\right\}\mu_1(0).
\end{equation}
For \(N> 2\) and \(q\ne 1\) (except for a finite number of times), the previous equation describes a relaxation of \(\mu_1\) towards zero. If \(q=1\) for \(t\ge t_0\) (eventually \(t_0=0\)), the first moment is conserved, \(\mu_1(t)=\mu_1(t_0)\).

Equation \eqref{eq:solmu1} for \(\mu_1(t)\) can be approximated for \(N\gg 1\). Namely, using the fact that
\begin{eqnarray}
  \prod_{0\le s<t}\left\{1-\frac{2[1-q(s)]}{N}\right\}&=&\exp\left\{\sum_{0\le s<t}\ln\left\{1-\frac{2[1-q(s)]}{N}\right\}\right\}\nonumber \\ &\simeq& \exp\left\{\sum_{0\le s<t}\left\{-\frac{2[1-q(s)]}{N}\right\}\right\},
\end{eqnarray}
we get
\begin{equation}
  \label{eq:mu1app}
  \mu_1(t)\simeq \mu_1(0)\exp\left\{-\frac{2[1-\overline q(t)]}{N\Delta t}t\right\}, \quad t>0,
\end{equation}
where
\begin{equation}
  \overline q(t)=\frac{\Delta t}{t}\sum_{0\le s< t}q(s), \quad t>0,
\end{equation}
is the time average of \(q\) until time \(t\). Expression~\eqref{eq:mu1app} is also obtained in the continuous-time approximation, in which \(\partial_t\) is replaced by the ordinary derivative \(d/dt\).

All other odd moments also tend to zero as time rises, provided \(q\ne0, 1\) (except in a finite set). Let us prove this results for \(1\le n\le N\) using (some sort of) induction. The case \(n=1\) has already been proved. Assuming the property is true for all odd numbers smaller than \(n\le N\), we have from Eq.~\eqref{eq:muodd}
\begin{equation}
  \label{eq:noddlenn}
  \partial_t \mu_n(t)=a(t)-\frac{2}{\Delta t}\left[\frac{n(n-1)}{2N^{2}}q+\frac{n}{N}(1-q)\right]\mu_n,
\end{equation}
where \(a(t)\) is a linear combination of the odd moments, with degree smaller than \(n\), hence by hypothesis \(a(t)\to 0\) as time rises. The general solution is of the form
\begin{eqnarray}
  \mu_n(t)&=&a(t-\Delta t)+a(t-2\Delta t)b(t-\Delta t)+a(t-3\Delta t)b(t-2\Delta t)b(t-\Delta t)\nonumber \\ && +\dots +a(0)b(\Delta t)\cdots b(t-\Delta t)+b(0)b(\Delta t)\cdots b(t-\Delta t)\mu_n(0) \nonumber \\ &=& \sum_{0\le s<t}a(s)\prod_{s<r<t}b(r)+\prod_{0\le r<t}b(r)\mu_n(0), 
\end{eqnarray}
with
\begin{eqnarray}
  \label{eq:bt}
  b(t)&=&1-\frac{n}{N^2}\left\{(n-1)q(t)+2N[1-q(t)]\right\}\in[-1,1]
\end{eqnarray}
for \(n\le N\) and any \(q:\mathbb R\to [0,1]\). The extreme values \(b=\pm 1\) can only be reached for \(q=0,1\). This way, for \(q\ne 0,1\) (except for a finite set of times), 
\begin{equation}
  \prod_{0\le r<t}b(r)\mu_n(0)\to 0.
\end{equation}
In addition,
\begin{equation}
  \sum_{0\le s<t}a(s)\prod_{s<r<t}b(r)=\frac{\sum\limits_{0\le s<t}a(s)\prod\limits_{0\le r\le s}b^{-1}(r)}{\prod\limits_{0\le r<t}b^{-1}(r)}
\end{equation}
which, using the Stolz-Cesàro criterion, tends to 
\begin{equation}
  \frac{a(t)\prod\limits_{0\le r\le t}b^{-1}(r)}{\prod\limits_{0\le r\le t}b^{-1}(r)-\prod\limits_{0\le r<t}b^{-1}(r)}= \frac{a(t)}{1-b(t)}\to 0.
\end{equation}

The case \(n>N\) can not be analysed from Eq.~\eqref{eq:noddlenn} using this same method, because the independent term \(a(t)\) becomes dependent of \(\mu_n(t)\). See \ref{appen:2} for a further discussion. However, a probability function \(P(\nu,t)\) defined on \(N+1\) values of \(\nu\) is completely defined by its moments of orders \(0,\ldots,N\). This has already been studied in \cite{khalil2018zealots}. In particular, odd (even) moments of degree larger than \(N\) are completely determined by the first \(N\) odd (even) moments. Hence, all odd moments tend to zero as time tends to infinity.  

\subsection{Even moments}
For the second moment, \(n=2\), we have:
\begin{equation}
  \label{eq:ecmu2}
  \partial_t \mu_2(t)=\frac{2-q(t)}{2N^2\Delta t}-\frac{2}{N^2\Delta t}\left\{q(t)+2N[1-q(t)]\right\}\mu_2(t),
\end{equation}
which is, again, a closed equation. The general solution can be written as
\begin{eqnarray}
  \mu_2(t)&=&a(t-\Delta t)+a(t-2\Delta t)b(t-\Delta t)+a(t-3\Delta t)b(t-2\Delta t)b(t-\Delta t)\nonumber \\ && +\dots +a(0)b(\Delta t)\cdots b(t-\Delta t)+b(0)b(\Delta t)\cdots b(t-\Delta t)\mu_2(0) \nonumber \\ &=& \sum_{0\le s<t}a(s)\prod_{s<r<t}b(r)+\prod_{0\le r<t}b(r)\mu_2(0), 
\end{eqnarray}
with
\begin{eqnarray}
  a(t)&=&\frac{2-q(t)}{2N^2}, \\
  b(t)&=&1-\frac{2}{N^2}\left\{q(t)+2N[1-q(t)]\right\}.
\end{eqnarray}

Proceeding as with \(\mu_1(t)\), the continuous-time expression of \(\mu_2(t)\) can be written as
\begin{eqnarray}
  \mu_2(t)&\simeq& \left\{\mu_2(0)+\overline c(t)\frac{t}{\Delta t}\right\}\exp\left\{-\frac{2}{N^2\Delta t}\left\{\overline q(t)+2N[1-\overline q(t)]\right\}t\right\} 
\end{eqnarray}
where \(\overline c(t)\) is the time average (til time \(t\)) of the function
\begin{equation}
  c(t)=\frac{2-q(t)}{2N^2} \exp\left\{\frac{2}{N^2\Delta t}\left\{\overline q(t)+2N[1-\overline q(t)]\right\}t\right\}.
\end{equation}
As it is apparent, the time evolution of \(\mu_2(t)\) is not simply given by the time average of \(q\), but also by the time average of a function of \(q(t)\) and \(\overline q(t)\).

For even \(n\ge 4\), a similar behaviour is expected. Moreover, from definition, it is easily seen that 
\begin{equation}
  0\le \mu_{n}(t)\le \frac{1}{2^2}\mu_{n-2}(t)\le \dots \le \frac{1}{2^{n-2}}\mu_2(t)\le \frac{1}{2^n}, \qquad n\ge 2.
\end{equation}

Odd and even moments have different time behaviours in general. While the odd moments tend to zero (provided \(q\ne 0,1\)) regardless of the functional form of \(q(t)\), the even moments have a more complex time dynamics. For instance, from Eq.~\eqref{eq:ecmu2} we see that \(\mu_2\) does not reach a constant value unless 
\begin{equation}
\frac{2-q(t)}{4{q(t)+2N[1-q(t)]}}
\end{equation}
is a constant. In fact, \(\mu_2(t)\) is driven by its difference with the previous expression.

An important conclusion from the previous study is that the probability function \(P(\nu,t)\) becomes a symmetric function of \(\nu\), with respect to \(\nu=1/2\), in the long time limit. Possible exceptions are when \(q=0\) or \(q=1\). 

\section{Shape preservation and transient extrema after a quench}
\label{app:constantrate-shapes}

For simplicity, we consider a complete graph with odd \(N\ge5\).
The same results can be proved for even \(N\ge6\), where the central
difference requires a separate argument. The case \(N=4\) is exceptional.
For example, the quench from \(q_0=0.93\) to \(q_{\mathrm{st}}=0.59\)
can skip the M shape because the boundary and central differences
change sign on the same update.

The system starts in the stationary distribution at \(q_0\) and
evolves at the constant post-quench value \(q=q_{\mathrm{st}}\),
with \(0<q_0,q<1\). Let \(P_i(k)=P(i/N,k\Delta t)\) and define
\(D_i(k)=P_i(k)-P_{i+1}(k)\). The distribution stays symmetric,
so we only need the differences on the right half, from
\(i=i_0=(N+1)/2\) to \(i=N-1\). The two equal central bins count
as one extremum and satisfy \(D_{i_0-1}(k)=0\). For a stationary
distribution the right-half differences are positive in the
unimodal phase, negative in the bimodal phase, and zero at
\(q_c=N/(N+1)\).

Write \(\Delta\nu=1/N\) and \(x_i=i\Delta\nu\). Let
\(u_i=(1-x_i)[1-q(1-x_i)]\) and \(d_i=x_i(1-qx_i)\) be the
probabilities of moving up and down by one bin in a single update,
from Eqs.~\eqref{eq:pimas} and \eqref{eq:pimen}. At a fixed
\(0<q<1\), detailed balance gives the stationary distribution
\cite{khalil2018zealots}
\begin{equation}
  \label{eq:pstac}
  P_{\mathrm{st}}(i/N\mid q)=\frac{w_i(q)}{\sum\limits_{j=0}^{N}w_j(q)},
  \qquad w_0(q)=1,\qquad
  w_i(q)=\prod_{j=0}^{i-1}\frac{u_j}{d_{j+1}}\quad (1\le i\le N).
\end{equation}
This distribution is symmetric because \(u_j=d_{N-j}\).

Subtracting
the updates for \(P_i\) and \(P_{i+1}\) gives
\begin{equation}
  \label{eq:quench-interior-differences}
  D_i(k+1)=u_{i-1}D_{i-1}(k)+a_iD_i(k)+d_{i+2}D_{i+1}(k),
  \qquad i_0\le i\le N-2,
\end{equation}
where \(a_i=\Delta\nu+q[1-2(x_i+\Delta\nu)(1-x_i)-(\Delta\nu)^2]>0\) for \(\Delta\nu\le1/5\).
The other coefficients are nonnegative. Thus, if all right-half
differences share a sign or are zero, an interior difference
that has that strict sign keeps it on the next update.
At the boundary, the same subtraction gives
\begin{equation}
  \label{eq:quench-boundary-differences}
  \begin{split}
  D_{N-1}(k+1)={}&u_{N-2}D_{N-2}(k)+a_{N-1}D_{N-1}(k)\\
    &+(1+\Delta\nu)[1-(1+\Delta\nu)q]P_N(k),
  \end{split}
\end{equation}
where \(a_{N-1}=\Delta\nu+q[1-2\Delta\nu-(\Delta\nu)^2]>0\).
The extra term has the sign of \(q_c-q\) whenever \(P_N(k)>0\).

\subsection{Same-phase quenches preserve the shape}

If \(q_0,q<q_c\), all right-half differences start positive.
The interior update preserves their signs, and the extra term
in the boundary update is nonnegative. Therefore all differences
stay positive at every update and the profile remains unimodal.
If \(q_0,q>q_c\), all differences start negative and the extra
term is nonpositive. The same argument gives a bimodal profile
at every update.

The argument also includes the flat profile. If \(q_0=q_c\),
the differences start at zero and acquire the sign selected by the
target side as the boundary term propagates inward. If \(q=q_c\),
the extra term vanishes and the original monotonicity is preserved
as the profile approaches the flat distribution.

\subsection{Crossing quenches produce W and M shapes}

When \(q_0\) and \(q\) lie on opposite sides of \(q_c\), the
initial and final stationary differences have opposite signs.
The finite birth--death chain at \(0<q<1\) is irreducible and
aperiodic, so it converges to the stationary distribution at \(q\).
There must therefore be a first update at which a right-half
difference has the opposite strict sign.

Up to that update, every difference has its initial sign or is
zero. Equation~\eqref{eq:quench-interior-differences} keeps the
interior differences strictly in their initial sign throughout
this interval, including the update of the first reversal.
Only \(D_{N-1}\) can reverse first. Symmetry gives the same
reversal at the left boundary.

For a \(\mathrm{U}\to\mathrm{B}\) quench, the endpoints become
maxima while the center is still a maximum. The bins next to the
endpoints are then minima, giving a W shape. For a
\(\mathrm{B}\to\mathrm{U}\) quench, the endpoints become minima
while the center is still a minimum. The bins next to the
endpoints are then maxima, giving an M shape.

\section{Critical point on complex networks}
\label{app:network-qc}

The results in the main text use the critical value \(q_c^{\mathrm{MF}}=N/(N+1)\) of the
complete graph as a reference. For finite-connectivity networks, however, the
location of the unimodal--bimodal crossover depends on the degree distribution.
Here we summarize two analytical estimates and the numerical check used for the
ER and SF network ensembles.

The analytical results in Refs.~\cite{carro2016noisy,peralta2018stochastic}
are written in terms of a spontaneous-switching rate \(a\) and an imitation rate
\(h\). In the parametrization used in this work,
\begin{equation}
  a=1-q, \qquad h=q,
\end{equation}
so that the relevant control parameter is \(a/h=(1-q)/q\). Let
\begin{equation}
  \sigma_k^2=\langle k^2\rangle-\langle k\rangle^2,\qquad
  C=\frac{\langle k^2\rangle}{\langle k\rangle^2}
   =1+\frac{\sigma_k^2}{\langle k\rangle^2}.
\end{equation}
The annealed-network approximation of Ref.~\cite{carro2016noisy} gives, to
leading order in \(N^{-1}\),
\begin{equation}
  \frac{a_c}{h}\simeq \frac{C}{N}.
\end{equation}
In terms of the imitation probability,
\begin{equation}
  q_c^{\rm ann}\simeq \frac{1}{1+C/N}.
  \label{eq:qc-ann}
\end{equation}

The stochastic pair approximation of Ref.~\cite{peralta2018stochastic}
improves this estimate by keeping the density of active links as an additional
slow variable. Its S2PA closure expands the fluctuations around the stochastic
dynamical attractor, rather than around the deterministic fixed point. This is
important close to the finite-size critical region, where the fluctuations of
the global state variable are not of the usual \(N^{-1/2}\) order. The resulting
critical point is
\begin{equation}
  \frac{a_c}{h}\simeq \frac{C}{N}\frac{\langle k\rangle-2}{\langle k\rangle-1},
\end{equation}
or, equivalently,
\begin{equation}
  q_c^{\rm S2PA}\simeq
  \frac{1}{1+\frac{C}{N}\frac{\langle k\rangle-2}{\langle k\rangle-1}}.
  \label{eq:qc-s2pa}
\end{equation}
Thus two effects compete. Degree heterogeneity increases \(C\) and tends to
lower \(q_c\). Finite connectivity enters through \((\langle k\rangle-2)/(\langle k\rangle-1)<1\), for
\(\langle k\rangle>2\), and tends to raise \(q_c\) with respect to the complete-graph value.

For the ensembles used to calibrate the critical point and simulate the
periodic protocols, we computed degrees directly from the stored adjacency
lists. The SF graphs in these ensembles have exact mean degree \(\langle k\rangle=4\).
Table~\ref{tab:network-qc-theory} compares the
complete-graph value, Eq.~\eqref{eq:qc-ann}, and Eq.~\eqref{eq:qc-s2pa}.

\begin{table}[!ht]
  \centering
  \begin{tabular}{c c c c c}
    \hline
    Network & \(\langle k\rangle\) & \(\sigma_k^2\) & \(q_c^{\rm ann}\) & \(q_c^{\rm S2PA}\) \\
    \hline
    ER & 4.0451 & 3.7020 & 0.987886 & 0.991832 \\
    SF & 4.0000 & 13.5554 & 0.981863 & 0.987835 \\
    \hline
  \end{tabular}
  \caption{Theoretical estimates of the critical imitation probability for the
  network ensembles with \(N=100\). The complete-graph value is  \(q_c^{\rm MF}=N/(N+1)=0.990099\).}
    \label{tab:network-qc-theory}
\end{table}

We also tested these estimates numerically. For each topology and each value
of \(q\), we generated \(5\times10^3\) stationary samples per network after a
preparation time of \(5\times10^4\)
single-node updates. The histogram defines a probability mass at each
\(\nu=i/N\), with \(\sum\limits_{i=0}^N P(i/N)=1\). The critical point was then estimated from
the condition that \(P(\nu)\) has the variance of a discrete uniform
distribution on \(\{0,1/N,\dots,1\}\),
\begin{equation}
  {\rm Var}_{\rm flat}(\nu)=\frac{N+2}{12N}.
\end{equation}
For \(N=100\), this value is \(0.085\). Linear interpolation of
\({\rm Var}(\nu)\) around this value gives the estimates in
Table~\ref{tab:network-qc-validation}.

\begin{table}[!ht]
  \centering
  \begin{tabular}{c c c c c}
    \hline
    Network & \(q_c^{\rm sim}\) & \(q_c^{\rm MF}-q_c^{\rm sim}\) &
    \(q_c^{\rm ann}-q_c^{\rm sim}\) & \(q_c^{\rm S2PA}-q_c^{\rm sim}\) \\
    \hline
    ER & 0.991178 & -0.001079 & -0.003292 & 0.000653 \\
    SF & 0.986336 & 0.003763 & -0.004473 & 0.001499 \\
    \hline
  \end{tabular}
  \caption{Numerical validation of the network critical point. The last three
  columns give the deviation of each theoretical estimate from the simulated
  crossing point.}
  \label{tab:network-qc-validation}
\end{table}

The S2PA estimate is the closest of the three in both ensembles. In ER the
finite-connectivity correction dominates over degree heterogeneity, producing a
critical value above \(N/(N+1)\). In SF networks the larger degree
heterogeneity dominates, and the critical value is shifted below the
complete-graph value.
\section{Second moment on complex networks}
\label{app:network-mu2}

In the complete graph, the central moment
\(\mu_2=\langle(\nu-1/2)^2\rangle\) obeys the closed equation
\eqref{eq:ecmu2}. This closure is lost on a complex network, because the
transition rate of a node depends on the local state of its neighbours. It is
nevertheless possible to obtain a closed approximation for the stationary value
of \(\mu_2\) by using the stochastic pair approximation of
Ref.~\cite{peralta2018stochastic}. We summarize the calculation here using the
notation of the present paper.

Let
\begin{equation}
  m=2\nu-1
\end{equation}
be the global magnetization. Since all protocols considered in the main text are
symmetric under exchange of the two states, \(\langle m\rangle=0\), and therefore
\begin{equation}
  \mu_2=\left\langle\left(\nu-\frac12\right)^2\right\rangle
  =\frac{\langle m^2\rangle}{4}
  =\frac{\sigma^2[m]}{4}.
  \label{eq:mu2-m-network}
\end{equation}
For a network with degree distribution \(P_{\mathrm{deg}}(k)\), define the degree moments
\begin{equation}
  M_1=\sum_k kP_{\mathrm{deg}}(k)=\langle k\rangle,\qquad M_2=\sum_k k^2P_{\mathrm{deg}}(k),
\end{equation}
and the effective system size
\begin{equation}
  N_{\rm eff}=N\frac{M_1^2}{M_2}.
  \label{eq:neff-network-mu2}
\end{equation}
The reduction in \(N_{\rm eff}\) is the leading effect of degree heterogeneity:
for fixed \(N\) and \(M_1\), broader degree distributions have larger \(M_2\)
and hence smaller \(N_{\rm eff}\).

We use the rates \(a\) and \(h\) defined in \ref{app:network-qc}.
In the pair approximation the deterministic density
of active links on the slow manifold is controlled by the positive solution of
\begin{equation}
  \xi =
  \frac{h(M_1-2)-2M_1a}{4h(M_1-1)}
  +
  \left[
  \left(
  \frac{h(M_1-2)-2M_1a}{4h(M_1-1)}
  \right)^2
  +
  \frac{M_1a}{2h(M_1-1)}
  \right]^{1/2}.
  \label{eq:xi-network-mu2}
\end{equation}
The S2PA result for the stationary variance of the global magnetization can be
written as
\begin{equation}
  N\sigma_{\rm st}^2[m]
  =
  \frac{h^2\xi^2}{2a+h\xi}
  \frac{N}{aN_{\rm eff}+h\xi}
  +\frac{2h\xi}{2a+h\xi}
  +\frac{aN_{\rm eff}}{aN_{\rm eff}+h\xi}.
  \label{eq:s2pa-varm-network}
\end{equation}
Combining Eqs.~\eqref{eq:mu2-m-network} and
\eqref{eq:s2pa-varm-network} gives the closed stationary estimate
\begin{equation}
  \mu_{2,\mathrm{st}}^{\mathrm{S2PA}}(q)
  =
  \frac{1}{4N}
  \left[
  \frac{h^2\xi^2}{2a+h\xi}
  \frac{N}{aN_{\rm eff}+h\xi}
  +\frac{2h\xi}{2a+h\xi}
  +\frac{aN_{\rm eff}}{aN_{\rm eff}+h\xi}
  \right],
  \label{eq:mu2-s2pa-network}
\end{equation}
with \(\xi\) given by
Eq.~\eqref{eq:xi-network-mu2}.

This expression is useful for interpreting the network Kovacs protocol because
it gives an analytical estimate of the stationary network variance. In the
simulations of Fig.~\ref{fig:network-kovacs}, however, the value of \(q_2\) is
calibrated using independent constant-\(q\) runs on the same network ensemble.
Thus the actual matching condition is
\begin{equation}
  \mu_2(t_w)=\mu_{2,\mathrm{st}}^{\mathrm{net}}(q_2),
  \label{eq:network-mu2-numerical-match}
\end{equation}
where \(\mu_{2,\mathrm{st}}^{\mathrm{net}}\) denotes the stationary value measured
numerically; Eq.~\eqref{eq:mu2-s2pa-network} is only an analytical approximation
to this quantity. 

The following point is independent of how the stationary value
is obtained: matching a single scalar does not imply that the full network state
is stationary. In units of Monte Carlo sweeps (\(\Delta t=1/N\)), the network transition rates are
\begin{equation}
  r_i^+=(1-s_i)\left[a+h\nu_i\right],\qquad
  r_i^-=s_i\left[a+h(1-\nu_i)\right],
  \qquad
  \nu_i=\frac{1}{k_i}\sum_j A_{ij}s_j.
\end{equation}
A flip of node \(i\) changes \(m\) by \(\pm2/N\). Hence
\begin{equation}
  \partial_t\langle m^2\rangle
  =
  \left\langle
  \frac{4m}{N}B_1+\frac{4}{N^2}B_2
  \right\rangle,
  \label{eq:dm2-network-generator}
\end{equation}
where
\begin{equation}
  B_1=\sum_i(r_i^+-r_i^-),\qquad
  B_2=\sum_i(r_i^++r_i^-).
\end{equation}
For the network rates above,
\begin{equation}
  B_1=-aNm+h\sum_i(\nu_i-s_i),
  \label{eq:b1-network-mu2}
\end{equation}
and
\begin{equation}
  B_2=aN+h\sum_i\left[s_i+\nu_i-2s_i\nu_i\right].
  \label{eq:b2-network-mu2}
\end{equation}
Equations~\eqref{eq:dm2-network-generator}--\eqref{eq:b2-network-mu2} show that
the evolution of the global variance depends on local fields and active-link
correlations, not only on \(\langle m^2\rangle\). Thus a state prepared by the
aging stage can satisfy Eq.~\eqref{eq:network-mu2-numerical-match} while still
having non-stationary values of the hidden network variables entering \(B_1\) and
\(B_2\). This is the mechanism behind the weak residual Kovacs response of
\(\mu_2\) observed in the network simulations.

\section{Study of \texorpdfstring{\(N=2\)}{N=2} agents}
\label{appen:2}
The case \(N=2\) can be explicitly solved. Using the following notation
\begin{eqnarray}
  &&p_0(t)=P(0,t), \\
  &&p_{\frac{1}{2}}(t)=P(1/2,t), \\
  &&p_1(t)=P(1,t),  
\end{eqnarray}
and the fact that \(p_{\frac12}=1-p_0-p_1\), the master equation can be written as
\begin{equation}
  \Delta t\,\partial_t\left(  
    \begin{array}{c}
      p_0\\
      p_1
    \end{array}
  \right)=\frac{2-q}{4}\left(
    \begin{array}{c}
      1\\
      1
    \end{array}
  \right)-\frac{1}{4}
  \left(
    \begin{array}{cc}
      6-5q&2-q\\
      2-q&6-5q
    \end{array}
  \right)\left(  
    \begin{array}{c}
      p_0\\
      p_1
    \end{array}
  \right).  
\end{equation}

The master equation is a difference equation of the form
\begin{equation}
  \vec p(t+\Delta t)=\vec a(t)+B(t)\vec p(t),
\end{equation}
with 
\begin{eqnarray}
  && \vec p=\left(
  \begin{array}{c}
    p_0\\ p_1
  \end{array}
\right), \\
  &&\vec a(t)=\frac{2-q(t)}{4}\left(
     \begin{array}{c}
       1 \\ 1
     \end{array}
   \right), \\\
  && B(t)=\frac{-1}{4}\left(
     \begin{array}{cc}
       2-5q(t)&2-q(t)\\
       2-q(t)&2-5q(t)
     \end{array}
   \right).
\end{eqnarray}

\subsection{Constant rates}

For constant \(q\) the solution to the master equation is easy to obtain. Its time evolution is given by the eigenvalues of \(B\) which are \(q\) and \(-1+3q/2\). If both are in the interval \((-1,1)\), i.e. if \(q\ne 0,1\),  then the system reaches a steady state given by
\begin{equation}
  \label{eq:pst}
  \vec p_{\mathrm{st}}=(I-B)^{-1}\vec a=\frac{2-q}{8-6q}\left(
       \begin{array}{c}
       1 \\ 1
     \end{array}
   \right).
\end{equation}

For \(q=0\) or \(q=1\) the evolution is less obvious. For \(q=0\), while Eq.~\eqref{eq:pst} still gives the steady state, it is not an attractor of the dynamics. As an example, for \(q=0\) the system follows a non-relaxing evolution:
\begin{equation}
  \left(
  \begin{array}{c}
    0 \\ 0
  \end{array}
\right) \to 
  \frac{1}{2}\left(
  \begin{array}{c}
    1 \\ 1
  \end{array}
\right) \to
  \left(
  \begin{array}{c}
    0 \\ 0
  \end{array}
\right) \to \dots
\end{equation}
For \(q=1\) any state 
\begin{equation}
  \left(
    \begin{array}{c}
      p_0 \\ 1-p_0
    \end{array}
  \right)
\end{equation}
is a steady state, including Eq.~\eqref{eq:pst} as a special case.

Known \(\vec p\) as a function of time, the moments \(\mu_n(t)\) are also known:
\begin{equation}
  \mu_n(t)=\frac{p_1(t)+(-1)^n p_0(t)}{2^n},
  \qquad n\ge1.
\end{equation}
This way,
\begin{align}
  \mu_0(t)&=1,\\
  \mu_n(t)&=\frac{\mu_1(t)}{2^{n-1}},
  && n=1,3,5,\ldots,\\
  \mu_n(t)&=\frac{p_0(t)+p_1(t)}{2^n},
  && n=2,4,6,\ldots.
\end{align}

Alternatively, we can obtain equations for the moments form the master equation and try to solve them, as we did in the main text, Eqs.~\eqref{eq:muodd} and \eqref{eq:mueven}. However, the solution method employed there gives rise to difficulties since, for \(n>N\) the coefficient \(b\) in Eq.~\eqref{eq:bt} is not in \((-1,1)\) in general. This can be, in principle, fixed by taking into account that \(a(t)\) and \(\mu_n(t)\) are not independent. Fortunately, for the relevant moments, \(n\le N\), this problem does not arise.

\section{Distribution shapes in the slow-driving limit}
\label{app:slow-driving-shapes}

If one changes $q$ infinitely slowly, then the probability distribution would follow the instantaneous stationary distribution, and only the standard Unimodal, Bimodal, and flat phases would appear. However, in our numerical results of section~\ref{sec:periodic} (see Fig.\ref{fig:periodic-peak-count}), we observe intermediate shapes even for large values of the period $T$. The question is then whether this shapes disappear at some large but finite value of $T$ or if they disappear only in the limit $T\to \infty$. To solve this problem, our strategy will be to compute how long different parts of the probability distribution take to respond after crossing $q_c$. We find that the boundaries changes before the center, hence giving rise to a new shape which is neither unimodal nor bimodal. The key point is that, as T increase, this interval between changes approach a constant time (which for \(N=100\) we compute to be \(2722\) updates), and hence the fraction of the cycle occupied by these
intermediate phases decreases as \(\Delta t/T\).

\subsection{The first correction to the stationary profile}

We introduce the normalized time \(s=t/T\), so that each update
increases \(s\) by \(\varepsilon=\Delta t/T\). The driving protocol
then reads \(q(s)=q_c+(1-q_c)\sin(2\pi s)\), and the slow-driving
limit corresponds to \(\varepsilon\to0\). Let \(\vec p_T(s)\) be the column vector of probabilities in the
periodic state and \(\vec p_{\mathrm{st}}(q)\) the stationary
probability vector at fixed \(q\). With \(K(q)\) the single-update
transition matrix, the master equation reads
\begin{equation}
  \vec p_T(s+\varepsilon)=K(q(s))\vec p_T(s),
\end{equation}
while \(K(q)\vec p_{\mathrm{st}}(q)=\vec p_{\mathrm{st}}(q)\).

Suppose that at some instant the distribution coincides with
the instantaneous stationary one. A single update leaves the
distribution unchanged, while the instantaneous stationary
distribution itself changes by
\(\varepsilon q'(s)\partial_q\vec p_{\mathrm{st}}(q(s))\)
to first order, where \(q'(s)=dq/ds\). The actual distribution
thus falls slightly behind the instantaneous stationary one. We therefore seek a solution of the form
\begin{equation}
  \label{eq:slow-driving-expansion}
  \vec p_T(s)=\vec p_{\mathrm{st}}(q(s))
  +\varepsilon q'(s)\vec r(q(s))+O(\varepsilon^2).
\end{equation}
Substituting into the master equation, using the stationary
condition and equating the first-order terms gives
\begin{equation}
  \partial_q\vec p_{\mathrm{st}}(q)+\vec r(q)
  =K(q)\vec r(q),
\end{equation}
since the change of the correction itself during one update
is of order \(\varepsilon^2\). Thus, defining \(L(q)=K(q)-I\),
the correction is determined by
\begin{equation}
  L(q)\vec r(q)=\partial_q\vec p_{\mathrm{st}}(q),
\end{equation}
with \(\vec r(q)\) symmetric and
\(\sum\limits_{i=0}^N r_i(q)=0\), as required by normalization.

\subsection{Reversal of the probability differences near a crossing}

Let \(s_c\) denote a crossing of \(q_c\), where the stationary
distribution is flat, \(p_{\mathrm{st},i}(q_c)=1/(N+1)\).
We introduce \(\ell=(s-s_c)/\varepsilon\), which measures the
number of updates elapsed since the crossing, and define
\(\vec v=\partial_q\vec p_{\mathrm{st}}(q_c)\). For fixed \(\ell\), expanding around the crossing gives
\(q(s)=q_c+\varepsilon\ell q'(s_c)+O(\varepsilon^2)\).
Substituting into Eq.~\eqref{eq:slow-driving-expansion},
we obtain
\begin{equation}
  p_{T,i}(s)=\frac{1}{N+1}
  +\varepsilon q'(s_c)
  [\ell v_i+r_i(q_c)]+O(\varepsilon^2).
\end{equation}

As in \ref{app:constantrate-shapes}, we characterize the shape
of the distribution through the differences between adjacent
probabilities on its right half,
\(D_i(s)=p_{T,i}(s)-p_{T,i+1}(s)\), with
\(i=N/2,\ldots,N-1\). In particular, \(D_{N/2}\) and
\(D_{N-1}\) determine whether the center and the boundary,
respectively, are maxima or minima. Subtracting the expressions
for adjacent bins gives
\begin{align}
  D_i(s)&=\varepsilon q'(s_c)(v_i-v_{i+1})
  [\ell-\tau_i]+O(\varepsilon^2),
  \label{eq:slow-driving-crossing}\\
  \tau_i&=-\frac{r_i(q_c)-r_{i+1}(q_c)}{v_i-v_{i+1}}.
\end{align}

Since \(q'(s_c)\ne0\) at both crossings, each difference
reverses sign, to leading order, when \(\ell=\tau_i\).
Thus, \(\tau_i\) is its delay in single-node updates.
Increasing \(T\) reduces the magnitude of the probability
differences through the factor \(\varepsilon\), while their
reversal times relative to the crossing remain finite.

To determine the ordering of these delays, we calculate the
denominator and numerator of \(\tau_i\) separately, using the
transition probabilities \(u_i\) and \(d_i\) introduced in
\ref{app:constantrate-shapes}. First, the stationary distribution satisfies detailed balance,
\(u_i p_{\mathrm{st},i}=d_{i+1}p_{\mathrm{st},i+1}\).
At the critical point, the flatness of the distribution implies
\(u_i(q_c)=d_{i+1}(q_c)=(N-i)(i+1)/[N(N+1)]\).
Differentiating the detailed balance condition with respect
to \(q\) and evaluating it at \(q_c\) gives
\begin{equation}
  \label{eq:slow-driving-stationary-slope}
  u_i(q_c)(v_i-v_{i+1})
  =\frac{d_{i+1}'(q_c)-u_i'(q_c)}{N+1}
  =-\frac{2i+1-N}{N^2}.
\end{equation}
Since the right-hand side is negative for \(i\ge N/2\),
\(v_i\) increases from the center towards the boundary.

Next, summing \(L(q_c)\vec r(q_c)=\vec v\) over bins
\(0,\ldots,i\), all transitions within this interval cancel.
Only the transitions between bins \(i\) and \(i+1\) remain,
giving, since \(u_i(q_c)=d_{i+1}(q_c)\),
\begin{equation}
  u_i(q_c)[r_{i+1}(q_c)-r_i(q_c)]
  =\sum_{j=0}^{i}v_j.
\end{equation}
Combining this expression with
Eq.~\eqref{eq:slow-driving-stationary-slope}, we obtain
\begin{equation}
  \tau_i=-\frac{N^2}{2i+1-N}\sum_{j=0}^{i}v_j.
\end{equation}
Finally, symmetry and normalization imply \(v_j=v_{N-j}\)
and \(\sum\limits_{j=0}^{N}v_j=0\). Hence,
\(\sum\limits_{j=0}^{i}v_j=\frac12\sum\limits_{j=N-i}^{i}v_j\), and
\begin{equation}
  \label{eq:slow-driving-delay}
  \tau_i=-\frac{N^2}{2}\,
  \frac{1}{2i+1-N}\sum_{j=N-i}^{i}v_j.
\end{equation}

The factor multiplying \(-N^2/2\) is the average of \(v_j\)
over an interval of \(2i+1-N\) bins centered on the middle
bin. As \(i\) increases, the interval incorporates two new
values larger than the previous average, since \(v_j\)
increases towards the boundaries. The average therefore
increases towards zero, implying
\begin{equation}
  \tau_{N/2}>\tau_{N/2+1}>\cdots>\tau_{N-1}>0.
\end{equation}
Thus, after either crossing of \(q_c\), the boundary reverses
first and the reversal propagates progressively towards the
center.

For \(N=100\), Eq.~\eqref{eq:slow-driving-delay} gives
\(\tau_{99}\simeq327.2\) and \(\tau_{50}\simeq3049.5\)
updates. During the approximately \(2722\) updates separating
these reversals, the boundary has acquired the character of
the new stationary profile while the center retains that of
the previous one. The distribution is therefore neither
unimodal nor bimodal. Hence, intermediate shapes
persist for arbitrarily slow finite driving, although the
fraction of the cycle they occupy decreases as \(1/T\) at
fixed \(\Delta t\) and vanishes in the adiabatic limit.

\section*{References}
\bibliographystyle{iopart-num}
\bibliography{references}

\end{document}